\documentclass[twocolumn]{aastex701}
\usepackage{amsmath}
\usepackage{subcaption}

\begin{document}

\title{BURSTT-OGA16: A Prototype VLBI Outrigger Station in Ogasawara, Japan}

\correspondingauthor{Hiroto Masaoka}
\author[orcid=0009-0003-5746-1510, gname=Hiroto,sname=Masaoka]{Hiroto Masaoka}
\affiliation{Department of Astronomy, School of Science, The University of Tokyo, 7-3-1 Hongo, Bunkyo-ku, Tokyo 113-0033, Japan}
\affiliation{Mizusawa VLBI Observatory, National Astronomical Observatory of Japan, 1-2-2 Mizusawa-Hoshigaoka, Oshu, Iwate 023-0861, Japan}
\email[show]{hmasaoka@g.ecc.u-tokyo.ac.jp}

\author[orcid=0009-0002-0932-8128, gname=Rafa Nanda,sname=Akilah]{Rafa Nanda Akilah}
\affiliation{Astronomical Science Program, The Graduate University for Advanced Studies, SOKENDAI, 2-21-1 Osawa, Mitaka, Tokyo, 181-8588, Japan}
\affiliation{Mizusawa VLBI Observatory, National Astronomical Observatory of Japan, 2-21-1 Osawa, Mitaka, Tokyo 181-8588, Japan}
\email{rafa.akilah@grad.nao.ac.jp}

\author[orcid=0009-0000-6996-4674, gname=Ryota,sname=Uchiumi]{Ryota Uchiumi}
\affiliation{Faculty of Science and Technology, Keio University, 3-14-1 Hiyoshi, Kohoku-ku, Yokohama, Kanagawa 223-8522, Japan}
\email{ryota.uchiumi@keio.jp}

\author[0000-0002-0060-7975]{Shih-Hao Wang}
\affiliation{Institute of Astronomy and Astrophysics, Academia Sinica,  Taipei 106319, Taiwan}
\affiliation{Leung Center for Cosmology and Particle Astrophysics, National Taiwan University, Taipei 106319, Taiwan}
\email{shwang@asiaa.sinica.edu.tw}

% Japanese members

\author[orcid=0000-0003-4058-9000, gname=Mareki,sname=Honma]{Mareki Honma}
\affiliation{Department of Astronomy, School of Science, The University of Tokyo, 7-3-1 Hongo, Bunkyo-ku, Tokyo 113-0033, Japan}
\affiliation{Mizusawa VLBI Observatory, National Astronomical Observatory of Japan, 1-2-2 Mizusawa-Hoshigaoka, Oshu, Iwate 023-0861, Japan}
\affiliation{Mizusawa VLBI Observatory, National Astronomical Observatory of Japan, 2-21-1 Osawa, Mitaka, Tokyo 181-8588, Japan}
\email{mareki.honma@nao.ac.jp}

\author[orcid=0000-0001-6675-0558]{Kazuyoshi Sunada}
\affiliation{Mizusawa VLBI Observatory, National Astronomical Observatory of Japan, 1-2-2 Mizusawa-Hoshigaoka, Oshu, Iwate 023-0861, Japan}
\email{kazu.sunada@nao.ac.jp}

\author[orcid=0000-0003-4046-2923]{Tomoaki Oyama}
\affiliation{Mizusawa VLBI Observatory, National Astronomical Observatory of Japan, 1-2-2 Mizusawa-Hoshigaoka, Oshu, Iwate 023-0861, Japan}
\email{t.oyama@nao.ac.jp}

\author[orcid=0000-0001-9399-5331, gname=Takuya,sname=Akahori]{Takuya Akahori}
\affiliation{Astronomical Science Program, The Graduate University for Advanced Studies, SOKENDAI, 2-21-1 Osawa, Mitaka, Tokyo, 181-8588, Japan}
\affiliation{Mizusawa VLBI Observatory, National Astronomical Observatory of Japan, 2-21-1 Osawa, Mitaka, Tokyo 181-8588, Japan}
\email{takuya.akahori@nao.ac.jp}

\author[orcid=0000-0003-0581-5973, gname=Shintaro,sname=Yoshiura]{Shintaro Yoshiura}
\affiliation{Institute for Advanced Research, Nagoya University, Furo-cho Chikusa-ku, Nagoya 464-8601, Japan}
\affiliation{Graduate School of Science, Division of Particle and Astrophysical Science, Nagoya University, Furocho, Chikusa-ku, Nagoya, Aichi 464-8602, Japan}
\email{yoshiura.shintaro.y5@f.mail.nagoya-u.ac.jp}

\author[orcid=0000-0002-4187-8747]{Yusuke Kono}
\affiliation{Mizusawa VLBI Observatory, National Astronomical Observatory of Japan, 2-21-1 Osawa, Mitaka, Tokyo 181-8588, Japan}
\email{kono.yusuke@nao.ac.jp}

\author[orcid=0000-0003-2955-1239, gname=Kohei,sname=Kurahara]{Kohei Kurahara}
\affiliation{Kobayashi-Maskawa Institute for the Origin of Particles and the Universe (KMI), Furo-cho, Chikusa-ku, Nagoya, Aichi 464-8601, Japan}
\email{kurahara.kohei.i7@f.mail.nagoya-u.ac.jp}

% BURSTT-OGA16 construction

% \author[0000-0002-0060-7975]{Shih-Hao Wang}
% \affiliation{Institute of Astronomy and Astrophysics, Academia Sinica,  Taipei 106319, Taiwan}
% \affiliation{Leung Center for Cosmology and Particle Astrophysics, National Taiwan University, Taipei 106319, Taiwan}
% \email{shwang@asiaa.sinica.edu.tw}

\author[orcid=0000-0002-6821-8669, gname=Tomotsugu,sname=Goto]{Tomotsugu Goto}
\affiliation{Institute of Astronomy, National Tsing Hua University, No. 101, Section 2, Kuang-Fu Road, Hsinchu City 30013, Taiwan}
\email{tomo@phys.nthu.edu.tw}

\author[orcid=0000-0001-7228-1428, gname=Tetsuya,sname=Hashimoto]{Tetsuya Hashimoto}
\affiliation{Department of Physics, National Chung Hsing University, No. 145, Xingda Rd., South Dist., Taichung, 40227, Taiwan}
\email{tetsuya@phys.nchu.edu.tw}

\author[orcid=0000-0003-2792-4978]{Yuri Uno}
\affiliation{Department of Physics, National Cheng Kung University, No.1,
University Road, Tainan City 70101, Taiwan}
\email{yuri.uno@gs.ncku.edu.tw}

\author[orcid=0009-0002-4043-4105]{Tsung-Ching Yang}
\affiliation{Department of Physics, National Chung Hsing University, No. 145, Xingda Rd., South Dist., Taichung, 40227, Taiwan}
\email{pipi4017der@gmail.com}

\author[orcid=0009-0001-9195-7494]{Vignesh V.V. Rao}
\affiliation{Department of Physics, National Chung Hsing University, No. 145, Xingda Rd., South Dist., Taichung, 40227, Taiwan}
\email{vigneshvavilla@gmail.com}

\collaboration{all}{The BURSTT-Ogasawara Team}

% Direct contribtion
\author[0000-0002-8698-7277]{Kai-Yang Lin}
\affiliation{Institute of Astronomy and Astrophysics, Academia Sinica,  Taipei 106319, Taiwan}
\email{kylin@asiaa.sinica.edu.tw}

\author[0000-0003-0340-0651]{Sujin Eie}
\affiliation{Institute of Astronomy and Astrophysics, Academia Sinica,  Taipei 106319, Taiwan}
\affiliation{Max-Planck-Institut für Radioastronomie, Auf dem Hügel 69, D-53121, Germany}
\email{astrosujin@gmail.com}

\author[0000-0001-9673-3134]{Jiwoo Nam}
\affiliation{Leung Center for Cosmology and Particle Astrophysics, National Taiwan University, Taipei 106319, Taiwan}
\affiliation{Department of Physics, National Taiwan University, Taipei 106319, Taiwan}
\email{jwnam@phys.ntu.edu.tw}

\author[0000-0003-2155-9578]{Ue-Li Pen}
\affiliation{Institute of Astronomy and Astrophysics, Academia Sinica,  Taipei 106319, Taiwan}
\affiliation{Canadian Institute for Theoretical Astrophysics, 60 St. George Street, Toronto, ON M5S 3H8, Canada}
\affiliation{Canadian Institute for Advanced Research, MaRS Centre, West Tower, 661 University Avenue, Suite 505}
\affiliation{Dunlap Institute for Astronomy and Astrophysics, University of Toronto, 50 St George Street, Toronto, ON M5S 3H4, Canada}
\affiliation{Perimeter Institute of Theoretical Physics, 31 Caroline Street North, Waterloo, ON N2L 2Y5, Canada}
\email{pen@asiaa.sinica.edu.tw}

% PI & Co'Is

% \author[0000-0003-2155-9578]{Ue-Li Pen}
% \affiliation{Institute of Astronomy and Astrophysics, Academia Sinica,  Taipei 106319, Taiwan}
% \affiliation{Canadian Institute for Theoretical Astrophysics, 60 St. George Street, Toronto, ON M5S 3H8, Canada}
% \affiliation{Canadian Institute for Advanced Research, MaRS Centre, West Tower, 661 University Avenue, Suite 505}
% \affiliation{Dunlap Institute for Astronomy and Astrophysics, University of Toronto, 50 St George Street, Toronto, ON M5S 3H4, Canada}
% \affiliation{Perimeter Institute of Theoretical Physics, 31 Caroline Street North, Waterloo, ON N2L 2Y5, Canada}
% \email{pen@asiaa.sinica.edu.tw}

\author[0000-0001-6573-3318]{Ming-Tang Chen}
\affiliation{Institute of Astronomy and Astrophysics, Academia Sinica,  Taipei 106319, Taiwan}
\affiliation{Institute of Astronomy and Astrophysics, Academia Sinica, 645 North Aohoku Place, Hilo, HI 96720 USA}
\email{mtchen@asiaa.sinica.edu.tw}

\author[0000-0001-5251-7210]{Pisin Chen}
\affiliation{Leung Center for Cosmology and Particle Astrophysics, National Taiwan University, Taipei 106319, Taiwan}
\affiliation{Department of Physics, National Taiwan University, Taipei 106319, Taiwan}
\email{pisinchen@phys.ntu.edu.tw}

% \author[0000-0001-9673-3134]{Jiwoo Nam}
% \affiliation{Leung Center for Cosmology and Particle Astrophysics, National Taiwan University, Taipei 106319, Taiwan}
% \affiliation{Department of Physics, National Taiwan University, Taipei 106319, Taiwan}
% \email{jwnam@phys.ntu.edu.tw}

% \author[0000-0002-6821-8669]{Tomotsugu Goto}
% \affiliation{Institute of Astronomy, National Tsing Hua University, No. 101, Section 2, Kuang-Fu Road, Hsinchu City 30013, Taiwan}
% \email{tomo@phys.nthu.edu.tw}

% \author[0000-0001-7228-1428]{Tetsuya Hashimoto}
% \affiliation{Department of Physics, National Chung Hsing University, No. 145, Xingda Rd., South Dist., Taichung, 40227, Taiwan}
% \email{tetsuya@phys.nchu.edu.tw}

\author[0000-0001-8551-2002]{Chin-Ping Hu}
\affiliation{Department of Physics, National Changhua University of Education, No. 1, Jinde Rd, Fuxing Village, Changhua City, Changhua, 50007, Taiwan}
\email{cphu0821@cc.ncue.edu.tw}

\author[0000-0002-0769-8283]{Yuan-Chang Hou}
\affiliation{Department of Electrical Engineering, National Ilan University, No. 1, Section 1, Shennong Rd, Siyuan Village, Yilan City, Yilan 260007, Taiwan}
\email{ychou@niu.edu.tw}

%% ASIAA

% analysis

% \author[0000-0002-8698-7277]{Kai-Yang Lin}
% \affiliation{Institute of Astronomy and Astrophysics, Academia Sinica,  Taipei 106319, Taiwan}
% \email{kylin@asiaa.sinica.edu.tw}

\author[0000-0001-7888-3470]{Daniel Baker}
\affiliation{Institute of Astronomy and Astrophysics, Academia Sinica,  Taipei 106319, Taiwan}
\email{dbaker@asiaa.sinica.edu.tw}

% \author[0000-0003-0340-0651]{Sujin Eie}
% \affiliation{Institute of Astronomy and Astrophysics, Academia Sinica,  Taipei 106319, Taiwan}
% \affiliation{Max-Planck-Institut für Radioastronomie, Auf dem Hügel 69, D-53121, Germany}
% \email{astrosujin@gmail.com}

\author[]{Somnath Dutta}
\affiliation{Institute of Astronomy and Astrophysics, Academia Sinica,  Taipei 106319, Taiwan}
\email{sdutta@asiaa.sinica.edu.tw}

% instrumentation
\author[0000-0002-5830-2226]{Chao-Te Li}
\affiliation{Institute of Astronomy and Astrophysics, Academia Sinica,  Taipei 106319, Taiwan}
\email{ctli@asiaa.sinica.edu.tw}

\author[0000-0002-5557-1439]{Chau-Ching Chiong}
\affiliation{Institute of Astronomy and Astrophysics, Academia Sinica,  Taipei 106319, Taiwan}
\email{ccchiong@asiaa.sinica.edu.tw}

\author{Jen-Chieh Cheng}
\affiliation{Institute of Astronomy and Astrophysics, Academia Sinica,  Taipei 106319, Taiwan}
\email{jccheng@asiaa.sinica.edu.tw}

\author{Chung-Cheng Chen}
\affiliation{Institute of Astronomy and Astrophysics, Academia Sinica,  Taipei 106319, Taiwan}
\email{mark@asiaa.sinica.edu.tw}

\author[0000-0003-4238-6469]{Hsien-Chun Tseng}
\affiliation{Institute of Astronomy and Astrophysics, Academia Sinica,  Taipei 106319, Taiwan}
\email{hctseng@asiaa.sinica.edu.tw}

\author{Shu-Hao Chang}
\affiliation{Institute of Astronomy and Astrophysics, Academia Sinica,  Taipei 106319, Taiwan}
\email{shchang@asiaa.sinica.edu.tw}

\author{Pai-An Chen}
\affiliation{Institute of Astronomy and Astrophysics, Academia Sinica,  Taipei 106319, Taiwan}
\email{paianchen@asiaa.sinica.edu.tw}

\author{Ta-Shun Wei}
\affiliation{Institute of Astronomy and Astrophysics, Academia Sinica,  Taipei 106319, Taiwan}
\email{tashun@asiaa.sinica.edu.tw}

\author{Chin-Ting Ho}
\affiliation{Institute of Astronomy and Astrophysics, Academia Sinica,  Taipei 106319, Taiwan}
\email{ctho@asiaa.sinica.edu.tw}

\author{Vigo Feng-Shun Wu}
\affiliation{Institute of Astronomy and Astrophysics, Academia Sinica,  Taipei 106319, Taiwan}
\email{fswu@asiaa.sinica.edu.tw}

\author[0000-0001-8783-6211]{Yu-Chieh Huang}
\affiliation{Institute of Astronomy and Astrophysics, Academia Sinica,  Taipei 106319, Taiwan}
\email{ydhuang@asiaa.sinica.edu.tw}

\author[]{Michael Chiang}
\affiliation{Institute of Astronomy and Astrophysics, Academia Sinica,  Taipei 106319, Taiwan}
\email{ccchiang@asiaa.sinica.edu.tw}

\author[0000-0001-9461-1141]{Sun-Kun King}
\affiliation{Institute of Astronomy and Astrophysics, Academia Sinica,  Taipei 106319, Taiwan}
\email{skking@asiaa.sinica.edu.tw}

%backend

\author[0000-0002-9893-2433]{Homin Jiang}
\affiliation{Institute of Astronomy and Astrophysics, Academia Sinica,  Taipei 106319, Taiwan}
\email{homin@asiaa.sinica.edu.tw}

\author[0009-0005-4098-8396]{Bishnu Kumar Sharma}
\affiliation{Institute of Astronomy and Astrophysics, Academia Sinica,  Taipei 106319, Taiwan}
\email{bksharma@asiaa.sinica.edu.tw}

\author[0000-0003-4708-5964]{Andrew Wang}
\affiliation{Institute of Astronomy and Astrophysics, Academia Sinica,  Taipei 106319, Taiwan}
\email{andrew@asiaa.sinica.edu.tw}

\author[0000-0003-4058-3303]{Chih-Yi Wen}
\affiliation{Institute of Astronomy and Astrophysics, Academia Sinica,  Taipei 106319, Taiwan}
\email{wency@asiaa.sinica.edu.tw}

\author[0000-0002-6495-8600]{Yao-Huan Tseng}
\affiliation{Institute of Astronomy and Astrophysics, Academia Sinica,  Taipei 106319, Taiwan}
\email{yhtseng@asiaa.sinica.edu.tw}

%% UTokyo/NAOJ
% \author[0009-0003-5746-1510]{Hiroto Masaoka}
% \affiliation{Department of Astronomy, School of Science, The University of Tokyo, 7-3-1 Hongo, Bunkyo-ku, Tokyo 113-0033, Japan}
% \affiliation{Mizusawa VLBI Observatory, National Astronomical Observatory of Japan, 1-2-2 Mizusawa-Hoshigaoka, Oshu, Iwate 023-0861, Japan}
% \email{hmasaoka@g.ecc.u-tokyo.ac.jp}

%% NTU

% \author[0000-0002-0060-7975]{Shih-Hao Wang}
% \affiliation{Institute of Astronomy and Astrophysics, Academia Sinica,  Taipei 106319, Taiwan}
% \affiliation{Leung Center for Cosmology and Particle Astrophysics, National Taiwan University, Taipei 106319, Taiwan}
% \email{shwang@asiaa.sinica.edu.tw}

\author[0000-0002-0563-4497]{Chung-Yun Kuo}
\affiliation{Leung Center for Cosmology and Particle Astrophysics, National Taiwan University, Taipei 106319, Taiwan}
\affiliation{Department of Physics, National Taiwan University, Taipei 106319, Taiwan}
\email{chungyunkuo@ntu.edu.tw}

\author[0009-0001-4371-6573]{Che-Wei Pai}
\affiliation{Leung Center for Cosmology and Particle Astrophysics, National Taiwan University, Taipei 106319, Taiwan}
\affiliation{Department of Physics, National Taiwan University, Taipei 106319, Taiwan}
\email{r13244002@ntu.edu.tw}

\author[]{Decmend Fang-Jie Ling}
\affiliation{Institute of Astrophysics, National Taiwan University, Taipei 106319, Taiwan}
\email{decmend01@gmail.com}

\collaboration{all}{The BURSTT Collaboration}

\begin{abstract} %% word limit: 260words

Precise localization of fast radio bursts (FRBs) within their host galaxies is essential for identifying progenitors and characterizing local environments. The Bustling Universe Radio Survey Telescope in Taiwan (BURSTT) is a wide-field array to localize bright nearby FRBs with Very Long Baseline Interferometry (VLBI). We present OGA16 (the Ogasawara 16-antenna array), the first international prototype outrigger station of BURSTT, located in Japan $\sim$2080~km from the main station in Fushan and operating at 400--800~MHz. We measure a delay stability of $<$0.16~ns RMS after calibration, an array system equivalent flux density (SEFD) of $\sim$300~kJy (10\% accuracy), and a Fushan--Ogasawara trigger latency of 131~ms (median) and $<$738~ms (99\%). We detect VLBI fringes of a giant radio pulse (GRP) from the Crab pulsar between OGA16 and the main station. These results demonstrate the station-level sensitivity, timing, and phase coherence required for triggered VLBI observations of FRBs, establishing OGA16 as a pathfinder for future outrigger stations and low-frequency VLBI networks.
%% (159 words)

\end{abstract}

%% PASP uses Unified Astronomy Thesaurus (UAT) concepts:



\section{Introduction} \label{sec:Intro}

Fast radio bursts (FRBs) are millisecond-duration radio transients whose dispersion measures generally exceed the expected Galactic contribution, indicating that most originate at extragalactic, often cosmological, distances \citep[e.g.,][]{Lorimer_2007, Thornton_2013}. 
Their extremely high brightness temperatures (${\sim}10^{32}$--$10^{36}~\mathrm{K}$) require coherent emission, but the responsible progenitors and emission mechanisms are still not well understood \citep[e.g.,][]{Petroff_2022, katz_2025}. 
To make progress on these puzzles, precise localization is essential: a host-galaxy association provides a redshift and global host properties, including morphology, stellar mass, and star-formation activity, while sub-galactic localization can associate a burst with a star-forming region, spiral arm, old stellar population, globular cluster, or galactic nucleus, thereby discriminating among progenitor channels \citep[e.g.,][]{Platts_2019}. Such a localization also enables rapid multiwavelength follow-up and helps separate propagation effects near the source from those accumulated along the line of sight. 
The association of FRB~20200428D with the Galactic magnetar SGR~1935+2154 and hard X-ray bursts illustrates the value of multiwavelength context for nearby bright events \citep{CHIME_2020,Bochenek_2020,Mereghetti_2020}. At extragalactic distances, Very Long Baseline Interferometry (VLBI) localizations of FRB~20121102A, FRB~20180916B, and FRB~20200120E connected these sources to distinct local environments \citep{Marcote_2017,Marcote_2020,Kirsten_2022}.

FRB detection and localization place different demands on an observing system. Many radio telescopes optimized for high sensitivity use large collecting areas but have a limited instantaneous field of view (FoV). Such instruments are well suited to targeted observations, whereas FRBs occur unpredictably in both time and sky position. Efficient detection therefore depends not only on sensitivity but also on continuous monitoring of a larger field. Precise localization, by contrast, requires high angular resolution from long-baseline interferometry, together with stable time and frequency references and voltage data that can be correlated across stations. A system designed to both detection and localize FRBs must therefore combine wide-field monitoring with long-baseline interferometry.

The Bustling Universe Radio Survey Telescope in Taiwan (BURSTT) addresses this trade-off by combining wide-field antenna elements for detection with a triggered VLBI network for localization \citep{Lin_2022, Lin_2026}. The main station has an instantaneous FoV of approximately ${\sim}10^4~\mathrm{deg}^2$, enabling continuous monitoring of a substantial fraction of the visible sky for rare bright events, including nearby bursts for which host-environment and multiwavelength studies are particularly informative. When the main station identifies a candidate, geographically separated outrigger stations preserve baseband voltage data for offline correlation. This architecture combines the survey efficiency of a compact wide-field array with the angular resolution of VLBI, while the independent sites help distinguish celestial bursts from local radio-frequency interference (RFI). A similar triggered-outrigger architecture is employed by the CHIME/FRB Outriggers program \citep{Lanman_2024,CHIMEOutriggers_2025}.

Here we present OGA16 (the Ogasawara 16-antenna array), the first international prototype outrigger station of the BURSTT collaboration. Located at the VERA Ogasawara facility in Japan, OGA16 provides a baseline of approximately 2080~km to the main station in Fushan. We report an end-to-end validation based on the single-station detection of a Crab giant radio pulse (GRP) and the detection of a VLBI fringe with the main station. Although these results do not yet constitute an FRB localization, together they demonstrate the sensitivity, frequency stability and phase coherence, and operational workflow needed for future triggered FRB observations. The station implementation described in Section~\ref{sec:overview} and the performance reported here provide a practical basis for future BURSTT outrigger deployments.

This paper is structured as follows. Section~\ref{sec:overview} describes the OGA16 system, including the site and its radio environment. Section~\ref{sec:stand-alone} characterizes the stand-alone performance of OGA16: calibration, beam response, sensitivity, radiometer-noise behaviour, and the detection of a Crab GRP. Section~\ref{sec:VLBI} reports the VLBI fringe test with the BURSTT main station. Section~\ref{sec:summary} summarizes the results and discusses future development.

\section{The OGA16 System} 
\label{sec:overview}

\begin{deluxetable}{ll}
\tabletypesize{\scriptsize}
\tablecaption{Main specifications of OGA16.\label{tab:OGA16_specs}}
\tablehead{
\colhead{Parameter} & \colhead{Specification}
}
\startdata
Longitude & $142^{\circ}13'0.956''$ E \\
Latitude & $27^{\circ}05'31.315''$ N \\
Elevation & 261.46~m \\
Baseline to Fushan & $\sim$2080~km \\
Frequency range & 400--800~MHz \\
Spectral channels & 1024 channels \\
Number of antennas & 16 LPDAs \\
Array configuration & $8\times2$ elements, 1~m spacing \\
Polarization & Single linear polarization \\
Field of view$^{\mathrm{a}}$ & ${\sim}80^{\circ}\times120^{\circ}$ at 600~MHz \\
Digital backend & Xilinx ZCU216 (RFSoC) \\
Sampling rate & 1.6~Gsps \\
ADC resolution & 14~bits \\
FFT length & 4096 points \\
Spectral resolution & 390.625~kHz \\
Time resolution & 0.625~ns (ADC); 2.56~$\mu$s (channelized) \\
Number of beams & 16 tied-array beams \\
Representative array SEFD$^{\mathrm{b}}$ & $\sim$300~kJy over 400--600~MHz
\enddata
\tablenotetext{a}{Full width at half maximum of an individual LPDA beam (E-plane $\times$ H-plane). The 16 tied-array beams tile this primary beam, so that the total sky coverage of OGA16 is approximately the same.}
\tablenotetext{b}{Representative system equivalent flux density (SEFD) of the array, i.e., of one tied-array beam, measured in Section~\ref{subsec:sensitivity}. Each beam coherently combines the signals from all 16 antennas, so ${\rm SEFD_{beam}} \approx {\rm SEFD_{antenna}}/N_{\rm ant}$ with $N_{\rm ant}=16$. The per-antenna SEFD, taken as the unweighted mean of the three independent estimates in Figure~\ref{fig:SEFD} ($\sim$5~MJy over 400--600~MHz, agreeing to within $\sim$10\%), gives ${\rm SEFD_{beam}}\sim300$~kJy.}
\end{deluxetable}

\begin{figure*}[t]
\centering
\includegraphics[width=\textwidth]{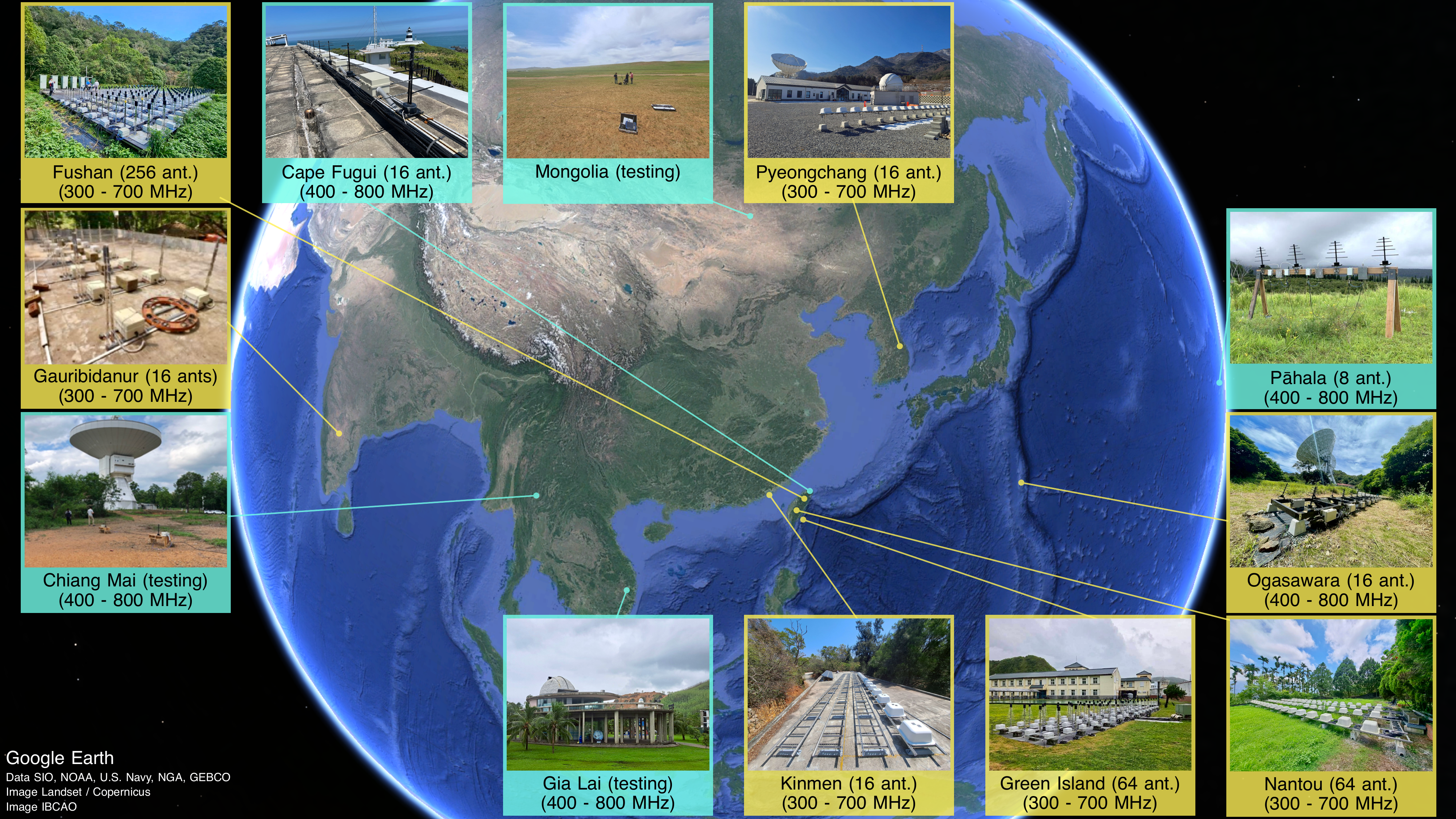}
\caption{Locations and operational status of the stations participating in the BURSTT International VLBI Network as of 2026 September. Yellow and cyan frames denote operating and under-testing stations, respectively. The number of deployed antennas at each site is indicated in parentheses. The Ogasawara station, highlighted in this work as the Japanese station, is one of the operating stations within the network.}
\label{fig:BURSTT_sites}
\end{figure*}

\begin{figure*}[t]
\centering
\includegraphics[width=\textwidth]{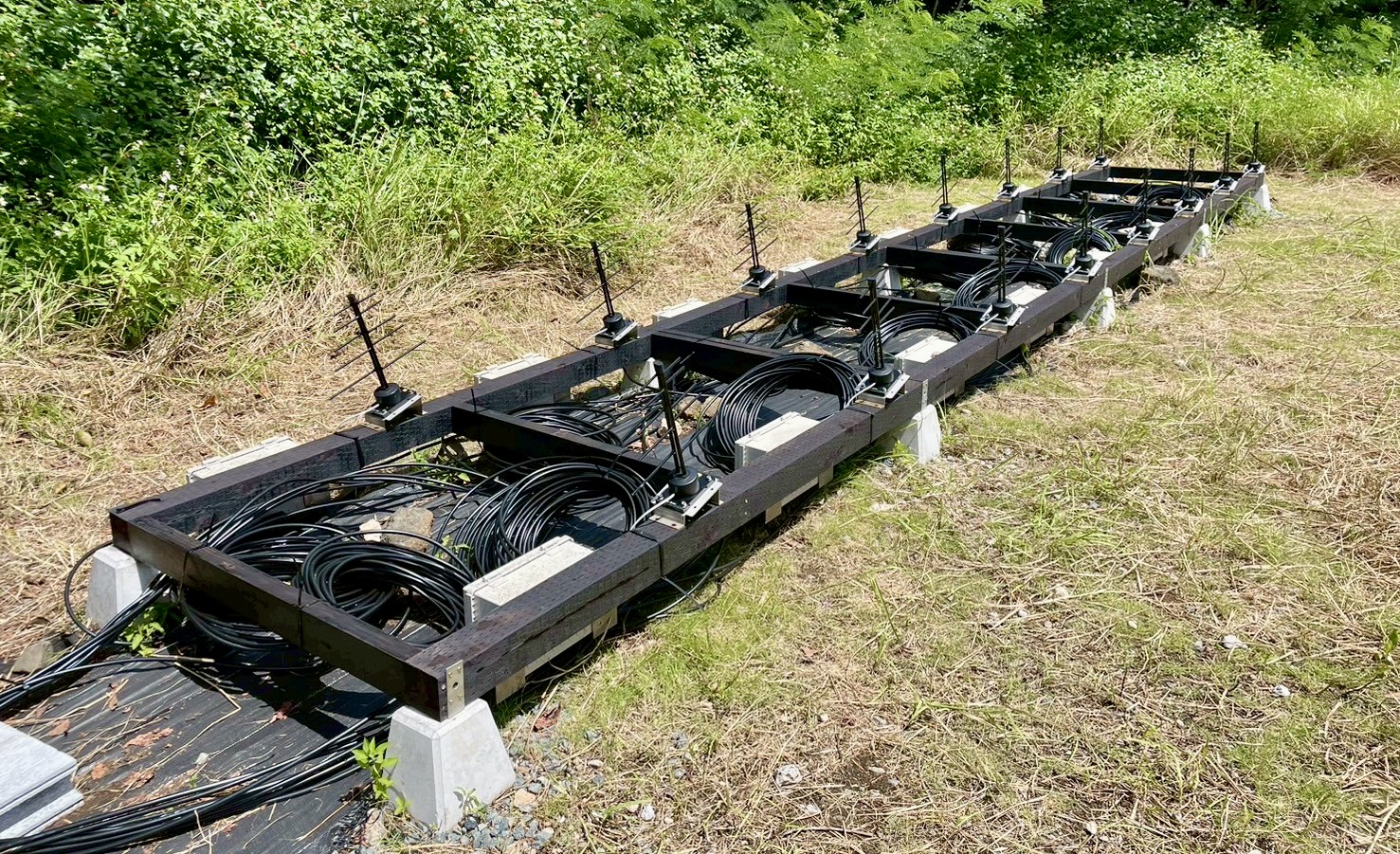}
\caption{Photograph of the BURSTT Ogasawara station prototype (OGA16) in Ogasawara, Japan. The 16 LPDAs are installed in an $8\times2$ rectangular layout with 1~m spacing, chosen for wind resistance and mechanical stability on the wooden support structure (Section~\ref{subsec:site}). The array is approximately aligned with the east--west direction, with a small site-dependent rotation of $-5.5^{\circ}$ that is accounted for in the phase calibration before beamforming. The front-end boxes are installed near the antenna feeds to provide the first- and second-stage amplification and bandpass filtering.}
\label{fig:OGA16_profile}
\end{figure*}

% --
OGA16 is the Japanese station of the BURSTT International VLBI Network
(Figure~\ref{fig:BURSTT_sites}), a compact 16-antenna outrigger deployed in
Ogasawara (Figure~\ref{fig:OGA16_profile}) and the first station to extend
BURSTT beyond Taiwan's domestic network. It follows the BURSTT station design
\citep{Lin_2022,Lin_2026}: broadband log-periodic dipole array (LPDA) antennas
receive the 400--800~MHz band, an RFSoC-based backend digitizes the signals,
and the complex voltages are coherently combined into tied-array beams. In
operation, the main station monitors a wide field of view for FRB candidates
and triggers OGA16 to dump the corresponding baseband data for offline VLBI
correlation. Table~\ref{tab:OGA16_specs} summarizes the main specifications.

\begin{figure*}[t]
\centering
\includegraphics[width=\textwidth]{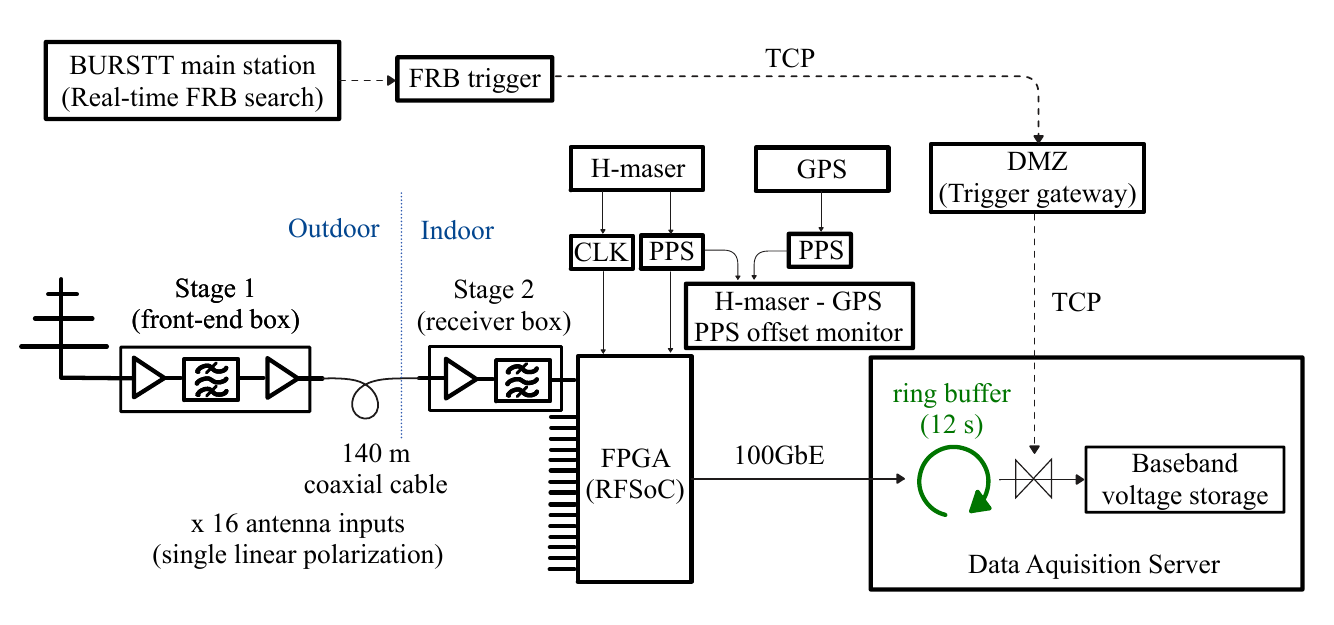}
\caption{Overview of the OGA16 signal-processing and triggered baseband recording system: signals from the 16 LPDAs pass through the analogue chain (Section~\ref{subsec:analogue}), are digitized and beamformed (Section~\ref{subsec:digital}), tagged using the station's timing system (Section~\ref{subsec:clock}), and continuously buffered until dumped to storage upon receipt of a trigger from the BURSTT main station (Sections~\ref{subsec:data} and~\ref{subsec:trigger}). DMZ: demilitarized zone, an intermediate network segment between the NAOJ network and the external network.}
\label{fig:system}
\end{figure*}

Figure~\ref{fig:system} presents the OGA16 system, implementing the core functions of a BURSTT station -- wide-field reception, a stable frequency reference, coherent beamforming, and triggered baseband capture -- each described in the following subsections. Relative to the main station, OGA16's key differences are a hydrogen maser frequency reference (Section~\ref{subsec:clock}), an $8\times2$ antenna layout set by the available site (Section~\ref{subsec:site}), and a beam pointing tilted westward to maximize sky overlap with the main station.
% --

\subsection{Site Description}
\label{subsec:site}

Chichi-Jima, the main island of the Ogasawara Islands, is a remote island approximately 1000~km south of central Tokyo, Japan. 
Its geographical isolation and low level of human activity are expected to give a quiet radio environment, which we confirmed in the 100--1000~MHz range with a dedicated site survey before construction (Section~\ref{sec:rfi_site}).

This island also hosts a station of the VLBI Exploration of Radio Astrometry (VERA) network, operated by the National Astronomical Observatory of Japan (NAOJ) \citep{Honma_2025}. This long-running geodetic and astrometric VLBI facility provides a stable frequency reference, timing distribution, technical expertise, and an established operations environment -- infrastructure that substantially reduces the technical and logistical risk of deploying a new long-baseline station.

The Fushan--Ogasawara separation yields a baseline of approximately 2080~km, corresponding to a nominal fringe spacing of $\lambda/B {\sim}50$~mas at 600~MHz. While the practical localization accuracy also depends on signal-to-noise ratio (SNR), bandwidth, and calibration quality, this baseline alone provides roughly a tenfold improvement in angular resolution over the BURSTT Taiwan network (maximum domestic baseline $\sim$330~km), directly addressing the host-galaxy localization goals in Section~\ref{sec:Intro}.

BURSTT stations are normally arranged in $16\times N$ rows (e.g., $16\times16$ for the main station, $16\times4$ for a standard outrigger); OGA16 instead uses an $8\times2$ layout for wind resistance and mechanical stability on its wooden support structure (Figure~\ref{fig:OGA16_profile}). Together with the existing VLBI infrastructure described above and the favourable RFI conditions established in Section~\ref{sec:rfi_site}, these factors led to the construction of OGA16 as the first international outrigger station of the BURSTT network. The design choices described below should therefore be read not only as instrument specifications, but as a practical example of implementing a BURSTT outrigger at an existing radio observatory.

\subsection{Radio Environment at the Site} 
\label{sec:rfi_site}

The 400--800~MHz BURSTT band overlaps with strong terrestrial signals such as digital television and mobile communications. The local RFI environment is therefore a key criterion for site selection: it limits the usable bandwidth and sensitivity, and sets the out-of-band rejection required of the analogue chain (Section~\ref{subsec:analogue}).

\begin{figure*}
\centering
\begin{minipage}{0.30\textwidth}
    \centering
    \includegraphics[width=\linewidth]{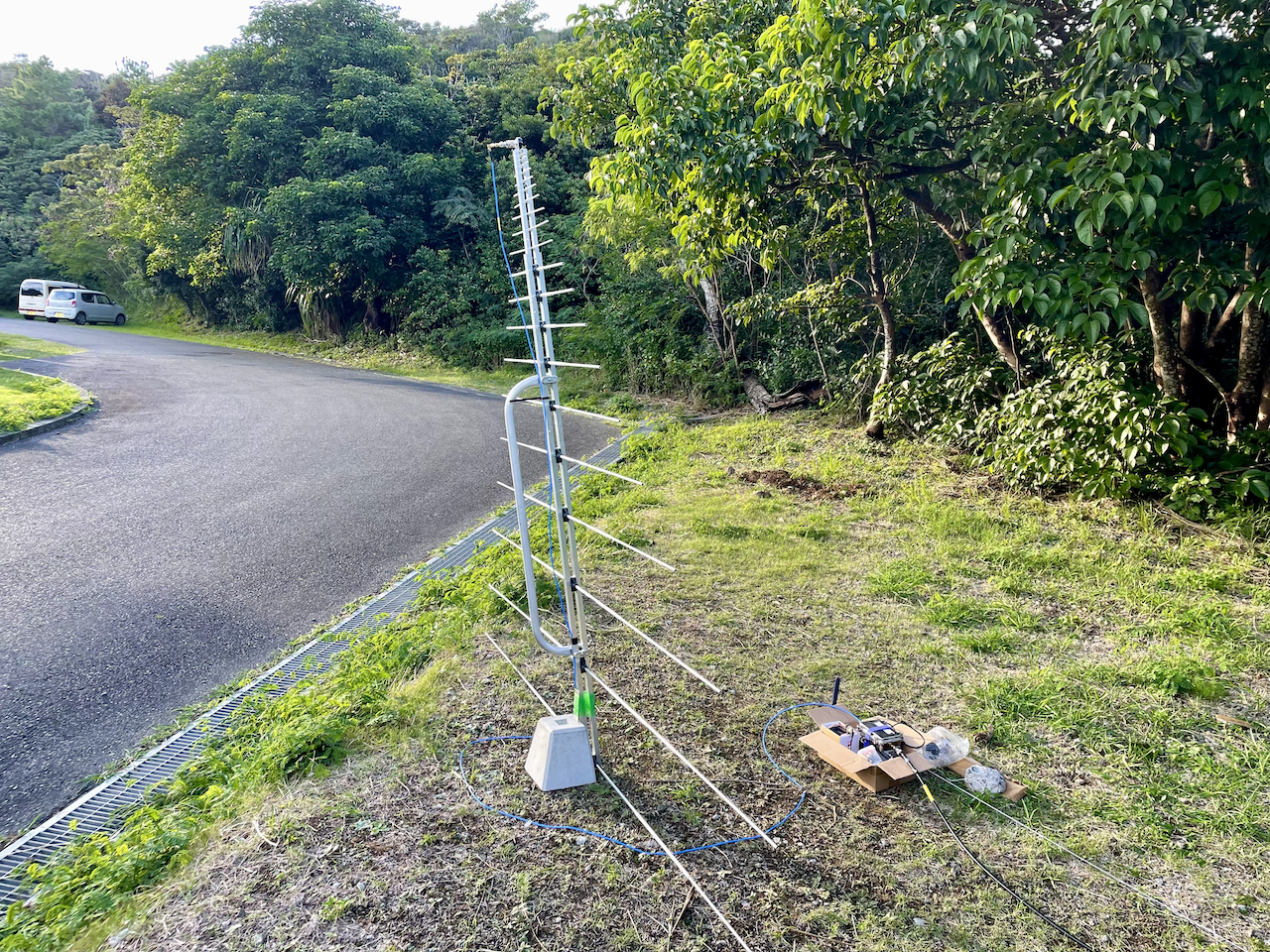}
    \par\smallskip\footnotesize\textbf{(a)} Survey setup
\end{minipage}
\hfill
\begin{minipage}{0.69\textwidth}
    \centering
    \includegraphics[width=\linewidth]{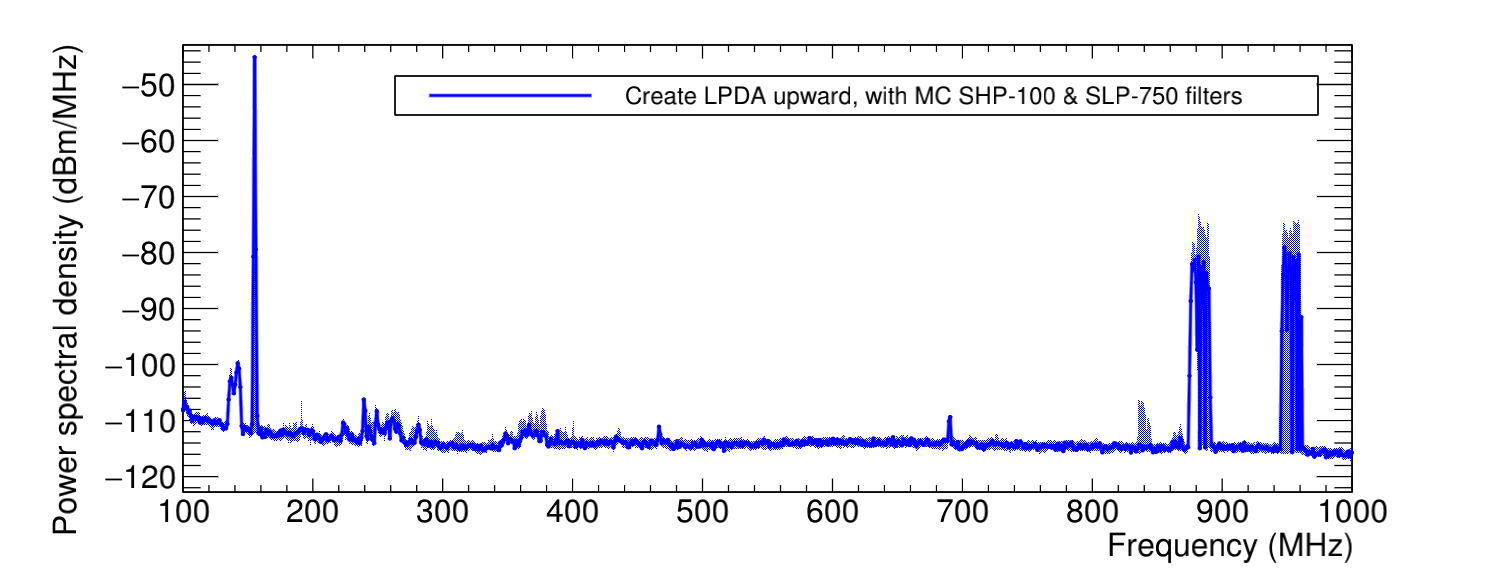}
    \par\smallskip\footnotesize\textbf{(b)} Representative spectrum
\end{minipage}
\caption{RFI survey at the OGA16 site in Ogasawara on 2024 November 20, with the antenna pointed toward zenith and its elements oriented east--west.
(a) Measurement setup: a Create CLP-5130 LPDA ($\sim$10~dBi gain over 50--1300~MHz), low-noise amplifiers (64~dB gain, $T_{\rm rx}\sim100$~K), and Mini-Circuits SHP-100+ (high-pass) and SLP-750+ (low-pass) filters with 3~dB cutoffs at $\sim$100 and $\sim$750~MHz, respectively.
(b) Spectrum recorded with a spectrum analyzer. The solid curve is the last scan (clear-write), and the shaded band spans the minimum- and maximum-hold traces. The front-end response is subtracted, with cable losses only approximately corrected.
}
\label{fig:RFI_survey}
\end{figure*}

On 2024 November 20, prior to construction, we surveyed the RFI at the Ogasawara site over 100--1000~MHz, covering both the science band and the out-of-band signals near the analogue filter edges. We used a dedicated wideband setup (Figure~\ref{fig:RFI_survey}a), different from the OGA16 front end. Signals above $\sim$750~MHz are attenuated by the low-pass roll-off and are shown without correction, so their levels are lower limits.

Within the 400--800~MHz band, the spectra (Figure~\ref{fig:RFI_survey}b) shows only a few narrow-band features and no strong broadband contamination, which is favorable for radio transient surveys because broadband impulsive RFI can cause false triggers, saturate the digitizer and front end, and force blanking of the entire band. Strong signals lie just outside the band: maritime and satellite communications below 400~MHz, including the Mobile User Objective System (MUOS) near 370~MHz \citep{Subash_2022}, and 4G mobile networks above 800~MHz.
% ---

\subsection{Analogue Chain}
\label{subsec:analogue}

\begin{deluxetable}{lll}
\tabletypesize{\scriptsize}
\tablewidth{0pt}
\tablecaption{Key components in the OGA16 analogue signal chain.\label{tab:analogue_components}} 
\tablehead{
\colhead{Stage} & \colhead{Component} & \colhead{Model Number}
}
\startdata
Antenna & 5-element LPDA & Mobile Mark Y42400WB \\
\tableline
Front-end box & Low-noise amplifier & ZX60-P33ULN+$^{\mathrm{a}}$ \\
(Stage 1) & Low-pass filter & SLP-750+$^{\mathrm{a}}$ \\
 & Power amplifier & ZKL-1R5+$^{\mathrm{a}}$ \\
 & Bias tee / DC injection & ZFBT-352-FT+$^{\mathrm{a}}$ \\
 \tableline
Long cable run & Coaxial cable$^{\mathrm{b}}$ & Canare CFD-400 \\
\tableline
Receiver box & Low-noise amplifier & Nooelec LaNA V3 \\
(Stage 2) & Band-pass filter$^{\mathrm{c}}$ & BFTC-615+$^{\mathrm{a}}$
\enddata
\tablenotetext{a}{Mini-Circuits.}
\tablenotetext{b}{Cable length is 140~m; the attenuation is 0.089~dB/m at 450~MHz and 0.128~dB/m at 900~MHz, corresponding to a total insertion loss of approximately 12.5~dB and 17.9~dB, respectively.}
\tablenotetext{c}{The band-pass filter is hand-tuned from the Mini-Circuits BFTC-615+ base component. The measured 3~dB passband is 430--760~MHz, with out-of-band rejection of approximately 70--80~dB below 300~MHz and 55~dB above 950~MHz, consistently across all units.}
\end{deluxetable}

Table~\ref{tab:analogue_components} summarizes the key hardware components used in the OGA16 analogue chain. Each LPDA is linearly polarized with a nominal gain of 6--8~dBi, and its broad beam ($80^{\circ}$ FWHM in the E-plane, $120^{\circ}$ in the H-plane) enables wide instantaneous sky coverage for radio transient surveys.
 
The analogue signal chain is designed to preserve signal integrity over long cable runs while keeping the signal level well above the system noise floor without saturating downstream components (Figure~\ref{fig:system}). The system adopts a direct sampling architecture: the voltage signals from individual antennas are digitized directly, without analogue frequency conversion to an intermediate frequency. The signal from each antenna is first fed into a dedicated BURSTT front-end box installed close to it. 

The front-end units are housed in weather-proof outdoor enclosures, inside which the electronics are sealed in shielded metal boxes. The shielding suppresses external electromagnetic interference (EMI) pickup and keeps internal emissions from radiating outward, avoiding both self-interference through coupling back into the antennas and impact on the local radio environment.

Each front-end box contains a low-noise amplifier (LNA; typical gain 20~dB, noise figure $\sim$0.5~dB) followed by a low-pass filter (LPF; $f_{\rm 3dB}=770$~MHz) that suppresses the strong out-of-band signals identified in Section~\ref{sec:rfi_site}, in particular the 4G mobile signals at 875--960~MHz, preventing saturation of the subsequent stages. A second-stage amplifier (typical gain 40~dB) then compensates for the cable attenuation (Table~\ref{tab:analogue_components}) before the signal reaches the observatory building.

Inside the building, a third-stage amplifier is followed by a hand-tuned band-pass filter (BPF; 3~dB passband 430--760~MHz) placed immediately before the analogue-to-digital converter (ADC). Because it follows the high-gain stages, the filter adds a negligible contribution to the system noise temperature, while suppressing out-of-band signals and noise, in particular aliasing about the 800~MHz Nyquist frequency.

\subsection{Digital Signal Processing} 
\label{subsec:digital}

The digital backend system of OGA16 follows the same basic signal-processing architecture as the BURSTT main station \citep{Lin_2022,Lin_2026}, ensuring compatibility within the BURSTT VLBI network. As illustrated in Figure~\ref{fig:system}, the analogue voltages from the 16 antennas are digitized directly by the 16 ADCs of a single radio-frequency system-on-chip (RFSoC) board; its model and sampling parameters are given in Table~\ref{tab:OGA16_specs}. The backend was developed within the BURSTT collaboration on this RFSoC platform using the open-source CASPER radio-astronomy library \citep{Hickish_2016}. The ADC sampling clock and data timestamps are referenced to the hydrogen maser clock (Section~\ref{subsec:clock}), a design that preserves both the short-term phase stability required for coherent beamforming and VLBI, as well as the absolute timing needed for transient triggering and offline correlation.

After digitization, the raw voltage stream from each antenna is passed through a 4-tap polyphase filter bank (PFB) with a Hamming window function and then through a 4096-point fast Fourier transform (FFT) to form the frequency-domain data stream (channel spacing and time resolution given in Table~\ref{tab:OGA16_specs}). Bins below 400~MHz are discarded, leaving 1024 channels spanning the 400--800~MHz observing band for subsequent processing. The PFB suppresses spectral leakage between adjacent channels and provides a stable channel bandpass response, important for both RFI mitigation and precision calibration.

The 16 channelized frequency-domain streams are then gathered on the RFSoC board for coherent beamforming. OGA16 forms 16 simultaneous tied-array beams by applying complex weights to each frequency channel and summing the weighted voltages coherently. 
In the current survey mode, the beams are arranged in a fixed $8\times2$ pattern on the sky---numerically coincident with, but independent of, the antennas' physical $8\times2$ layout---that tiles the full LPDA primary beam (Table~\ref{tab:OGA16_specs}). 
The instantaneous sky coverage of OGA16 therefore approximately matches that of an individual LPDA. During routine observations, the full beam pattern is pointed approximately $18^{\circ}$ west of the zenith to maximize the instantaneous overlap in FoV coverage with the BURSTT main station. Because beamforming is performed after channelization, the complex weights can be adjusted independently as a function of frequency, compensating for instrumental delays, geometric delays, and bandpass-dependent phase terms. The complex beamformed voltages are then requantized to 4+4-bit complex values, reducing the transport data rate to fit the limited transfer bandwidth of the 100 Gigabit Ethernet (100~GbE) links while retaining sufficient dynamic range for transient detection and interferometric analysis \citep{Lin_2026}.

The channelized antenna-based and beamformed data products are packetized on the FPGA and transmitted via user datagram protocol (UDP) packets through 100~GbE optical links to a high-throughput network interface card (NIC) in the backend server (Table~\ref{tab:server_specs}). At the server side, incoming packets are reordered, checked for integrity, and written into a ring-buffer-based recording system that retains recent baseband data for triggered dumps (Section~\ref{subsec:trigger}).

\begin{deluxetable}{ll}
\tabletypesize{\scriptsize}
\tablewidth{\linewidth}
\tablecaption{OGA16 server specifications.\label{tab:server_specs}}
\tablehead{
\colhead{Component} & \colhead{Specification}
}
\startdata
CPU & Intel Core i7-14700K$^{\mathrm{a}}$ \\
Motherboard & ASRock Z790 Pro RS \\
Memory & DDR5-5600, 196~GB \\
Storage & Gen4 SSD, 1~TB \\
Network interface & NVIDIA ConnectX-6 Dx EN$^{\mathrm{b}}$
\enddata
\tablenotetext{a}{8 performance cores + 12 efficiency cores, 28 threads.}
\tablenotetext{b}{model: MCX623106AN-CDAT.}
\end{deluxetable}

Table~\ref{tab:server_specs} summarizes the hardware specifications of the OGA16 backend server used for packet reception, buffering, and recording. For the present baseband mode, the sustained data rate is 6.45~GB/s, and buffered data are organized into blocks of approximately 0.845~GB, corresponding to about 0.125~s each. Of the server's 133~GB of hugepage memory, 93~GB is currently allocated to the ring buffer, providing a maximum capacity of about 110 blocks ($\sim$14.4~s) of continuous baseband data.

In routine operation, we adopt a smaller working buffer of 96 blocks (81~GB, $\sim$12.6~s). It is long enough to capture the full dispersive sweep of a triggered pulse across the 400--800~MHz band for dispersion measures up to $\mathrm{DM}{\sim}600~\mathrm{pc\,cm^{-3}}$: for example, dispersion delay across the 400–800 MHz band is about 1~s for the Crab pulsar ($\mathrm{DM}=56.7~\mathrm{pc\,cm^{-3}}$) and about 10~s for an FRB with $\mathrm{DM}=500~\mathrm{pc\,cm^{-3}}$.

The server backend supports multiple recording products, from
high-bit-depth antenna voltages for commissioning to low-data-rate
intensity streams for routine monitoring, described in
Section~\ref{subsec:data}.

\subsection{Clock System} 
\label{subsec:clock}

High-precision timing is the most important system-level requirement for a BURSTT outrigger station: VLBI correlation requires that the voltage streams recorded at OGA16 and the main station remain synchronized with precise time and frequency references. Clock errors introduce residual delay and fringe-rate errors, which bias the derived source position and degrade fringe coherence, making it harder to detect. This section describes the timing infrastructure introduced in Section~\ref{subsec:digital} in detail.

OGA16 uses the hydrogen maser clock of the Ogasawara VERA station, whose long-term stability is well established from decades of VERA astrometric observations \citep[e.g.,][]{Honma_2025}. The maser receives the absolute UTC epoch from GPS once, at initialization, and thereafter runs independently, generating the 10~MHz reference for the RFSoC sampling clock and the 1~PPS signal used to time-tag the recorded data.

The millisecond-order integration duration used in the BURSTT VLBI correlation, comparable to that of FRBs, does not strictly require maser-level stability: a GPS-disciplined rubidium clock, used at most BURSTT stations \citep{Lin_2026}, provides sufficient coherence. OGA16 and the Pyeongchang station in South Korea (Figure~\ref{fig:BURSTT_sites}) use a hydrogen maser simply because they were deployed at existing VLBI facilities. 
This choice has a practical benefit: the maser provides a sufficiently stable reference while OGA16 commissions the network's other new components, such as trigger transfer and long-baseline correlation. A hydrogen maser improves the phase coherence at long integration times, whereas the drift of a rubidium clock matters only if it changes between the acquisition of an inter-station calibration solution and the target observation; this interval will be assessed in future work (Section~\ref{sec:VLBI}).

The maser--GPS PPS offset is recorded continuously during routine operations, providing independent verification of the maser's long-term accuracy. The sampling clock itself is not actively steered by GPS; instead, residual clock offsets are measured and compensated for during offline correlation, as is standard in VLBI analysis.

\subsection{Observation Modes and Data Products} 
\label{subsec:data}

The OGA16 backend generates multiple data products for commissioning diagnostics, triggered transient capture, and VLBI observations, balancing information content against the available data rate. In practice, these products are organized into three primary observation modes: a high-bit-depth antenna-voltage mode (hereafter the 16-bit mode) for commissioning and calibration, a beamformed baseband mode (hereafter the baseband mode) for VLBI analysis and triggered transient capture, and a beamformed intensity mode (hereafter the intensity mode) for pulsar and calibrator observations. Relative to the 16-bit mode, the baseband mode adds coherent beamforming, which sums the 16 antenna signals into beams to improve sensitivity, and 4+4-bit complex requantization, which reduces the data volume per frame by a factor of 4 so that every frame can be transferred at 6.45~GB s$^{-1}$. The intensity mode reduces the data rate further by integrating to $\sim$1~ms resolution. Table~\ref{tab:data_modes} summarizes the properties of these three modes.

\begin{deluxetable*}{lcccccc}
\tabletypesize{\scriptsize}
\tablecaption{Summary of OGA16 observation modes and data products.\label{tab:data_modes}}
\tablehead{
\colhead{Mode} & \colhead{Data product} & \colhead{$\Delta t^{\mathrm{a}}$} & \colhead{$\Delta \nu^{\mathrm{b}}$} & \colhead{Data rate} & \colhead{Recording type} & \colhead{Primary use} \\
}
\startdata
16-bit mode & antenna voltages & 2.56~$\mu$s & 390.625~kHz & 25.6~GB s$^{-1}$$^{\mathrm{c}}$ & Snapshot & Commissioning / calibration \\
Baseband mode & beamformed voltages & 2.56~$\mu$s & 390.625~kHz & 6.45~GB s$^{-1}$ & Ring-buffer dump & Triggered transient / VLBI \\
Intensity mode & beamformed intensity & $\sim$1~ms & 390.625~kHz & 32~MB s$^{-1}$ & Continuous & Pulsar and calibrator observations \\
\enddata
\tablenotetext{a}{Time resolution of the recorded data product. For the 16-bit and baseband modes, this is the channelized voltage-sample interval after the 4096-point FFT. For the intensity mode, this is the typical integration time.}
\tablenotetext{b}{Frequency channel resolution of the recorded data product.}
\tablenotetext{c}{The nominal rate of 25.6~GB s$^{-1}$ is reduced by transferring one in every four frames, due to the 100~GbE bandwidth limit.}
\end{deluxetable*}

\subsubsection{16-bit antenna-voltage data for commissioning and calibration} 
\label{subsubsec:16bit-mode}

The 16-bit mode records the channelized voltages from each antenna individually, before beamforming and requantization, and therefore provides the highest-fidelity view of the instrumental response of each input. Each spectral frame retains the native 2.56~$\mu$s and 390.625~kHz resolution of the channelizer, corresponding to 25.6~GB s$^{-1}$ for the 16 antennas. Because of the 100~GbE bandwidth limit, only one in every four frames is transferred, giving 6.45~GB s$^{-1}$ per FPGA (Table~\ref{tab:data_modes}).

Because of this high data rate, the 16-bit mode is used for short-duration diagnostic snapshots rather than for continuous observation. It is primarily used during installation and commissioning to evaluate the analogue signal chain, measure relative delays and antenna-to-antenna bandpass shapes, verify synchronization among the 16 inputs, and determine initial gain and phase calibration solutions later applied to coherent beamforming for routine monitoring, triggered baseband capture, and VLBI observation.

\subsubsection{Beamformed baseband mode for VLBI and triggered transient capture} 
\label{subsubsec:baseband-mode}

The baseband mode is the principal beamformed voltage recording mode for science observations that require phase information, especially triggered transient capture and VLBI observation. In this mode, OGA16 first applies the antenna-based calibration derived from the 16-bit mode and forms coherent beams, then records the channelized complex voltages of these beams -- rather than the voltages from all individual antennas -- at the same time and frequency resolution as the 16-bit mode (Table~\ref{tab:data_modes}). After 4+4-bit complex requantization, the aggregate data rate is 6.45~GB s$^{-1}$ for the full 16-beam output. Unlike lower-fidelity intensity data, the baseband mode retains the amplitude and phase information needed for coherent offline analysis.

This makes the baseband mode useful in two complementary ways. First, for VLBI observations, the recorded beamformed voltages can be correlated offline with simultaneous data from the other BURSTT stations (e.g., the main station in Fushan, $\sim$2080~km away); the resulting cross-correlation is used to search for fringes, measure residual delay and fringe rate, and determine precise source localization with the $\sim$2080 km baseline. Second, for radio-transient surveys, the same data product preserves the complex voltages (amplitude and phase) around a burst candidate at the native 2.56~$\mu$s resolution, enabling post-trigger reprocessing with improved calibration and RFI filtering, as well as coherent dedispersion, which requires the phase information that intensity data lack.

Because the 6.45~GB s$^{-1}$ data rate is too high for continuous recording, baseband mode relies on a ring buffer on the server (Section~\ref{subsec:digital}) together with the real-time trigger framework (Section~\ref{subsec:trigger}). OGA16 continuously writes the beamformed baseband stream into the buffer; when an alert is received from the BURSTT main station, the relevant time range is dumped from the buffer into hard disk drives and preserved for offline VLBI correlation and transient analysis. In this way, OGA16 retains the voltage information needed for VLBI without continuously archiving the full baseband data stream.

\subsubsection{Beamformed intensity mode for continuous observations} 
\label{subsubsec:intensity-mode}

The intensity mode records time-integrated beamformed intensities for commissioning and continuous standalone monitoring. It is derived from the same coherently formed beams as the baseband mode, but the complex voltages are converted to detected power and time-integrated to a typical resolution of $\sim$1~ms, preserving the native 390.625~kHz spectral resolution. The standard output is a time-frequency waterfall for each of the 16 beams, with samples recorded as UInt16 values. This corresponds to a data rate of 2~MB s$^{-1}$ per beam, or 32~MB s$^{-1}$ for all 16 beams. Discarding the voltage phase information and integrating in time thus reduces the data volume by more than two orders of magnitude relative to the baseband mode.

This mode is designed for applications where temporal continuity is prioritized over preserving the full voltage information. The beamformed intensity streams can be searched in real time or offline for dispersed pulses, used to monitor the stability of the formed beams, and inspected for changes in the local RFI environment or system gain. They also provide a practical data product for commissioning observations that require more extended integration time, since the data can be archived continuously without relying on a trigger. Since the phase information is discarded, the intensity mode cannot support coherent offline VLBI correlation (Section~\ref{subsubsec:baseband-mode}); this is the role of the triggered baseband dumps.

% The intensity mode cannot support coherent offline VLBI correlation, since the phase information is already discarded (Section~\ref{subsubsec:baseband-mode}). Its role is therefore complementary to the baseband mode: intensity data provide continuous single-station sensitivity to transient candidates and system behavior, while triggered baseband dumps preserve the short intervals that require voltage-level reanalysis and VLBI localization. In this sense, the three observation modes form a natural hierarchy -- high-bit-depth channelized antenna voltages for engineering diagnostics, beamformed baseband data for triggered VLBI analysis, and beamformed intensity streams for continuous observations. 

\subsection{Realtime Trigger from BURSTT in Taiwan} 
\label{subsec:trigger}

An important operational goal of OGA16 is to preserve channelized baseband data when a transient candidate is detected in real time by the BURSTT main station. To enable this, we implemented a trigger transfer system based on the Transmission Control Protocol (TCP) between Fushan and Ogasawara: when the pulse-searching server identifies an FRB candidate, it generates a trigger packet that is transmitted to the OGA16 backend, which then dumps the corresponding time segment from the local baseband ring buffer described in Section~\ref{subsec:digital}. 
We evaluate whether the end-to-end trigger latency is sufficiently low to enable simultaneous FRB observations.

Figure~\ref{fig:system} summarizes the trigger transfer architecture. To characterize its performance, we carried out a dedicated latency test in which trial TCP triggers were sent from Taiwan to Ogasawara once per minute over a 3-day period (4,543 trials), recording the transmission timestamp at the main station and the reception timestamp at OGA16; the trigger latency is defined as the difference between these two times.

\begin{figure*}
\centering
\begin{minipage}[b]{0.65\textwidth}
    \centering
    \includegraphics[width=\linewidth]{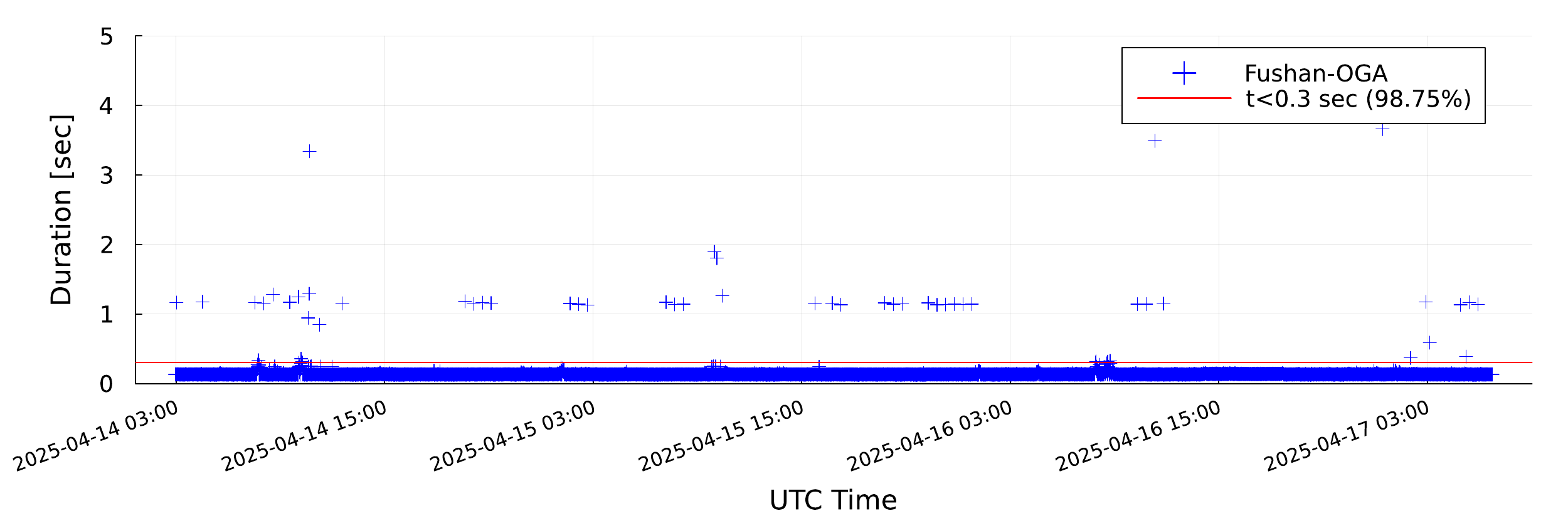}
    \par\smallskip\footnotesize\textbf{(a)} Transfer time of each test trigger
\end{minipage}
\hfill
\begin{minipage}[b]{0.32\textwidth}
    \centering
    \includegraphics[width=\linewidth]{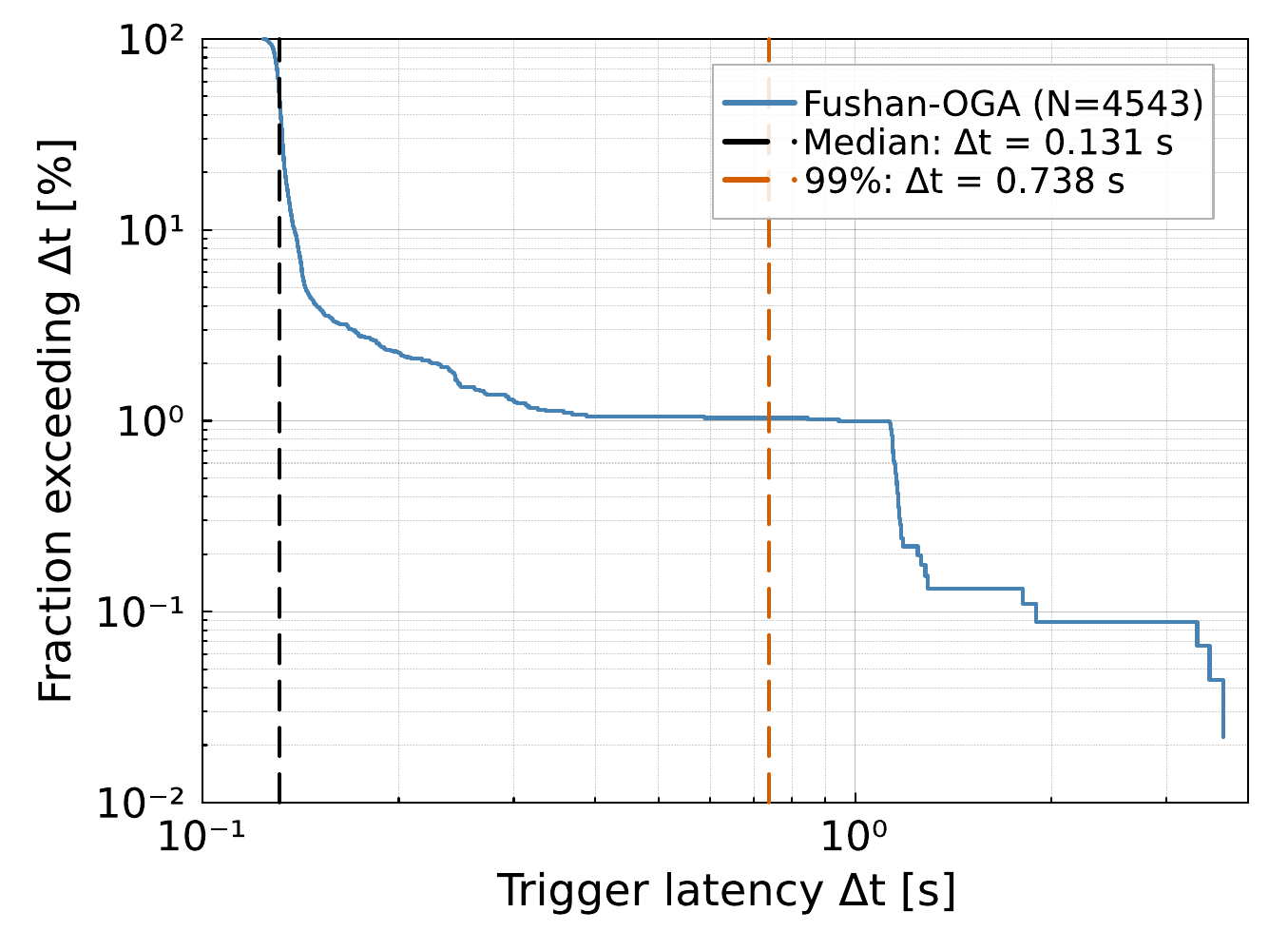}
    \par\smallskip\footnotesize\textbf{(b)} CCDF of $\Delta t$
\end{minipage}
\caption{Trigger-transfer performance between the BURSTT main station in
Fushan, Taiwan, and the OGA16 outrigger station in Ogasawara, measured with
4543 test trigger packets sent at 1-minute intervals over three days (2025
April 14--17). The transfer time $\Delta t$ is defined as the elapsed time
between packet transmission at Fushan and receipt at OGA16.
(a) $\Delta t$ of each test trigger as a function of time. The link remained
continuously available throughout the monitoring period, with no sustained
outages.
(b) Complementary cumulative distribution (CCDF) of $\Delta t$, that is, the
fraction of triggers whose transfer time exceeds a given value. Both axes are
logarithmic. Dashed lines mark the median (131~ms, CCDF~$=0.5$) and the
99th percentile (738~ms, CCDF~$=0.01$). The complementary form is adopted in
preference to the cumulative distribution because it keeps the rare
long-latency tail -- which sets the completeness of the buffered dumps --
visible on logarithmic axes.}
\label{fig:trigger_performance}
\end{figure*}

The resulting latency distribution is shown in Figure~\ref{fig:trigger_performance}. The median trigger latency is 131~ms, and 99\% of trials are received within 738~ms, with no sustained communication outages during the 3-day monitoring interval. This is a small fraction of the $\sim$12.6~s ring-buffer duration, which is sized to hold the dispersive sweep of the target sources (Section~\ref{subsec:digital}), so the TCP trigger path is fast and stable enough for real-time operation.

\section{Characterization and Performance : Stand-alone Single Station}
\label{sec:stand-alone}

This section reports the on-sky performance of OGA16 as a stand-alone station. Residual in-band RFI (Section~\ref{sec:rfi_site}) is removed at the analysis stage by median absolute deviation (MAD) clipping, as described in Section~\ref{subsec:sensitivity}.

\subsection{Calibration}
\label{subsec:calibration}

Coherent beamforming with OGA16 requires a complex gain calibration for each antenna element, correcting for phase and amplitude differences introduced by cable length, analogue gain, filter response, and digitizer phase; without this correction, these differences reduce the sensitivity of the tied-array beams. We derive these corrections directly from Sun observations recorded in the 16-bit mode, which preserves the full antenna-voltage information needed for calibration.

For each time sample and frequency channel, we form the complex cross-correlation matrix of the 16 antenna signals. Because the Sun is by far the brightest source in these data, the largest eigenvalue of this matrix corresponds to the solar signal, and the associated eigenvector gives the relative complex response of the 16 antennas to the Sun, following \citet{Kocz_2010}. This eigenvector-based approach extracts the common astronomical mode while suppressing weaker uncorrelated noise. Its phase contains both the geometric phase expected from the Sun's known position and the instrumental phase of each antenna's signal path; subtracting the modeled geometric phase (via an Earth-rotation delay model) isolates the residual instrumental phase, which mainly reflects quasi-static path-length differences such as cable length and analogue signal-chain response. Its amplitude, after normalizing to a reference antenna, gives the multiplicative gain correction needed to place all antenna voltages on a common relative scale. Together, the resulting phase and amplitude terms define the complex beamforming weights applied before coherent summation.

\begin{figure*}[t]
\centering
\includegraphics[width=\textwidth]{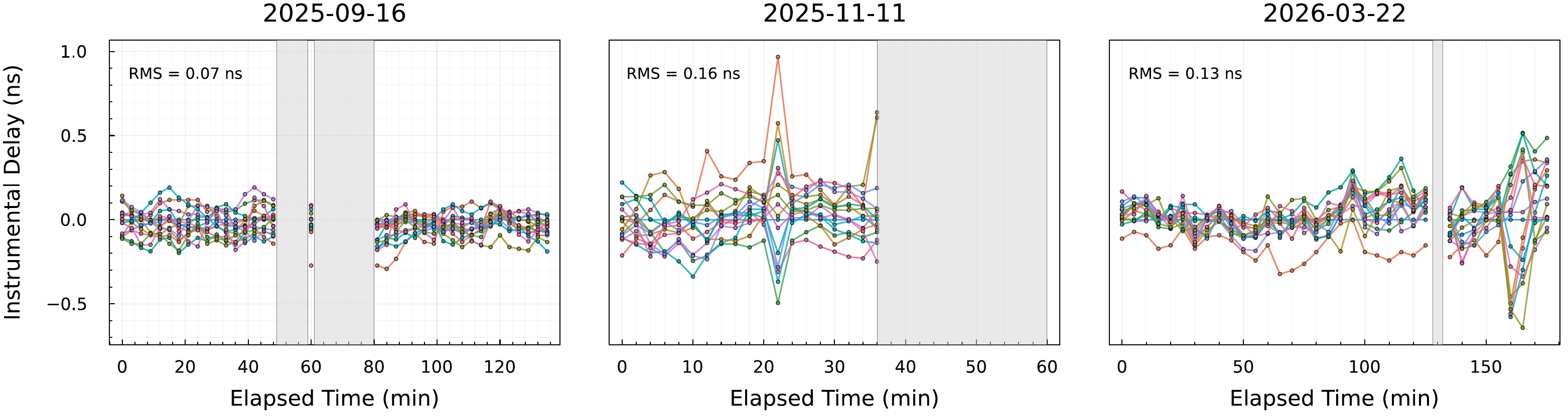}
\caption{
Instrumental-delay stability of the OGA16 observation system, evaluated from the 16-element cross-correlation analysis of Sun observations described in Section~\ref{subsec:calibration}. The delay for each antenna was derived from the residual visibility phase after correction for the geometric delay, using Antenna~1 as the phase reference. The measurements were performed over 1--3~hr intervals on 2025 September 16, November 11, and 2026 March 22. Different colors denote the 16 individual antenna elements. For each antenna and epoch, the plotted value represents the residual delay with respect to the mean delay of that antenna over all epochs. The standard deviation calculated across all antennas for each observation date is shown in the upper-left corner of the panel. Low-quality time ranges in which the solar fringe was not reliably detected, primarily because of strong radio-frequency interference, are shown as gray-shaded regions and were excluded from the analysis.
}
\label{fig:tau_stability}
\end{figure*}

The calibration is derived once and applied as fixed beamforming weights; no recalibration is performed at the time of a trigger. A key requirement is that a solution be accurate enough for coherent summation and remain valid between its acquisition and a trigger.
Figure~\ref{fig:tau_stability} shows the stability of the derived instrumental-delay solution relative to the phase reference antenna (at the south-west corner of the array; Figure~\ref{fig:OGA16_profile}): the residual delays remain stable within each observation run and are repeatable across epochs (spanning 187 days; RMS $<0.16$~ns), except when the solar fringe is degraded by strong RFI. This indicates that the dominant instrumental terms are quasi-static rather than rapidly varying, supporting the reliability of solar-derived calibration for practical beamforming. For independent errors among the elements, a delay error of 0.16~ns RMS corresponds to a phase error of 0.4--0.8~rad over 400--800~MHz, that is, a loss of coherent gain of about 8--28\%. This procedure provides the per-element complex gain solution used in the analyses that follow.
OGA16 has so far been calibrated only on the three epochs of Figure~\ref{fig:tau_stability}, so a routine recalibration interval has not been established. The day--night variation of the delays, which cannot be measured with the Sun alone, also remains to be characterized.

The solar calibration corrects direction-independent terms (path delay and gain). Direction-dependent terms, such as element patterns, mutual coupling, and ground reflection, are not calibrated, and the solution has not been tested directly with bright sources at several declinations. This remains a limitation of the present calibration.

\subsection{Beam Response}
\label{subsec:beam_response}

The calibration procedure in Section~\ref{subsec:calibration} provides the complex gains needed to phase up the 16 antenna signals; a separate validation is required to confirm that these weights produce the intended response in the sky. We tested the full beamforming chain using the Sun as a bright, compact test source, recorded in the intensity mode (Section~\ref{subsubsec:intensity-mode}): the calibrated antenna voltages were combined into 16 simultaneous beams in the standard $8\times2$ survey grid (Section~\ref{subsec:digital}), with the northern row pointed toward the zenith and the southern row pointed (68$^\circ$) away from the zenith toward the south, and the Sun's transit through these beams was compared with the expected response.

\begin{figure*}[t]
\centering
\includegraphics[width=\textwidth]{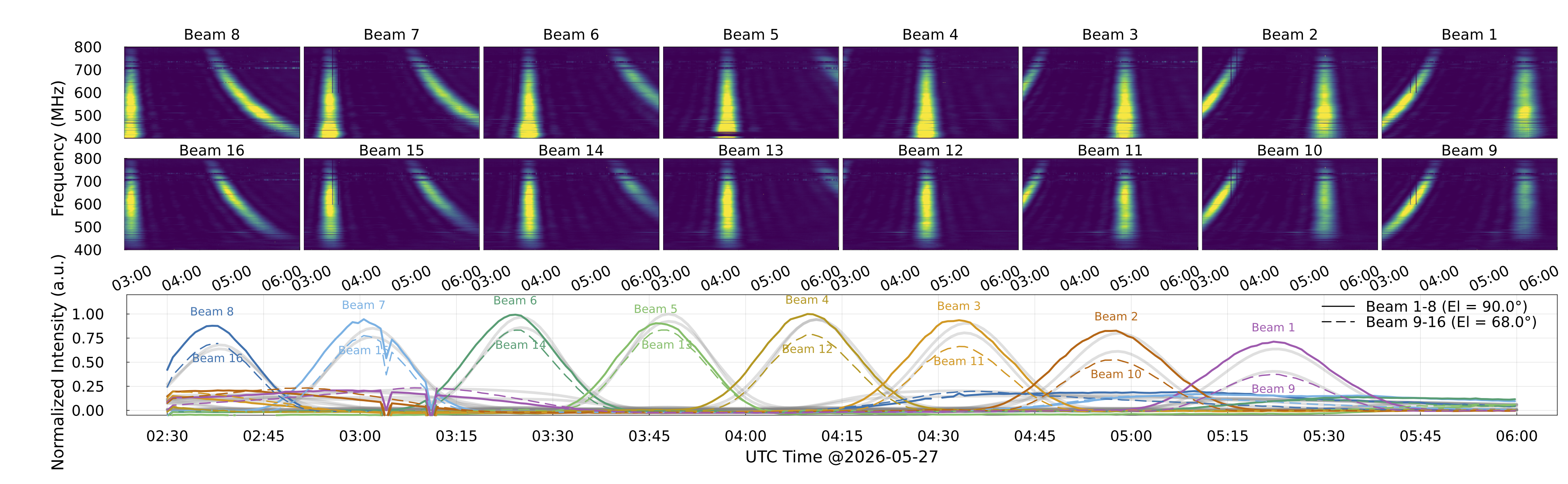}
\caption{Beam response of OGA16 measured from a solar observation conducted on 2026 May 27. (Top) Waterfall plots of the beamformed power as a function of time and frequency for the 16 simultaneous beams: the upper row shows the northern beams and the lower row shows the southern beams, offset by 68$^{\circ}$ from the zenith toward the south, with the beams in each row spread along the east--west direction.. The solar transit is detected across the full observation band, with the frequency-dependent structure reflecting the chromatic response of the phased array. (Bottom) Frequency-averaged beam responses as a function of time, compared with simulated responses (gray curves); solid and dashed curves denote the northern and southern rows of beams, respectively. The measured peak times and relative amplitudes broadly match the simulated 16-beam pattern after applying the calibration solutions from Section~\ref{subsec:calibration}.
}
\label{fig:beam_response}
\end{figure*}

Figure~\ref{fig:beam_response} shows the result. The time--frequency waterfalls (top) show a coherent solar transit in every beam across the full 400--800~MHz band, indicating that the beamforming is stable across the band. The frequency-averaged response (bottom) further shows that the measured peak times follow the expected east--west ordering of the beams, and that the relative amplitudes broadly match the simulated 16-beam pattern---confirming that the calibration solutions are applied correctly and that the beams are steered to their intended sky positions. The response also shows the expected chromatic behavior of a fixed-aperture phased array, with the beam width and sidelobe structure varying across 400--800~MHz; characterizing this frequency dependence in detail will help refine calibration accuracy in future work.

These results confirm that OGA16 operates as a calibrated phased-array station, supporting its use for the sensitivity measurements and single-station transient tests described in the following sections.

\subsection{Sensitivity}
\label{subsec:sensitivity}

We quantify the sensitivity of OGA16 using the SEFD, which allows direct comparison across observation modes and predicts the detectability of calibrators, pulsars, and FRBs. We derive the SEFD with three independent methods: a measurement of the system noise temperature of the analog chain, a beamformed measurement using the Sun, and an interferometric imaging method. In all three methods, RFI-contaminated samples are identified and removed using the MAD clipping applied independently along the time and frequency axes of the waterfall data.

The first estimate is based on an analogue-system measurement of the effective system noise temperature, $T_{\rm sys}^{*}$, with the Y-factor method, using a 50~$\Omega$ terminator at the input of the front-end module as the reference load of known noise temperature:

\begin{equation}
    T^*_{\rm sys} = \frac{T_{\rm room}}{\frac{P_{\rm R}}{P_{\rm sky}} - 1},
\end{equation}
where $T_{\rm room}\approx300$~K is the room temperature measured at the site, and $P_{\rm R}$ and $P_{\rm sky}$ are the powers (in mW) measured for the reference and sky states, respectively. The Sun and Milky Way contributions toward the pointing direction are modeled and subtracted; the feed contribution is not captured, as the terminator replaces the antenna. We then convert $T^{*}_{\rm sys}$ to the SEFD of a single antenna:

\begin{equation}
    \mathrm{SEFD}=\frac{2 k_{\mathrm{B}} T^*_{\mathrm{sys}}}{A_{\mathrm{eff}}}=\frac{8\pi k_{\mathrm{B}} T^*_{\mathrm{sys}}}{\lambda^2 G},
\end{equation}
where $k_{\mathrm{B}}$ is the Boltzmann constant, $A_{\mathrm{eff}} = \lambda^2 G / 4\pi$ is the effective aperture area of each antenna, $G$ is the (linear) antenna gain, and $\lambda$ is the observing wavelength. 

The second method uses beamformed observations of the Sun obtained in the intensity mode. After applying the calibration and beamforming weights from Sections~\ref{subsec:calibration} and \ref{subsec:beam_response}, we measure the SNR of the solar signal in the tied-array beam, using the RMS of post-sunset data as the noise. The frequency-dependent SEFD then follows from the radiometer equation as
\begin{equation}
    \mathrm{SEFD}=\frac{S_{\rm src}}{\mathrm{SNR}}\sqrt{n_{\rm pol}Bt},
\end{equation}
where $S_{\rm src}$ is the solar flux density, $n_{\rm pol}=1$ is the number of polarizations recorded by OGA16, $B$ is the bandwidth, and $t$ is the integration time. We take $S_{\rm src}$ from the Radio Solar Telescope Network observations at Learmonth provided by the Australian Space Weather Forecasting Centre\footnote{\url{https://sws.bom.gov.au/World_Data_Centre/1/10}} ($\sim6\times10^{5}$~Jy at 410~MHz and $\sim7.5\times10^{5}$~Jy at 610~MHz), linearly interpolated in frequency across 400--800~MHz (extrapolated beyond 610~MHz).

The third method is based on interferometric imaging of the Sun, using visibilities from all antenna pairs recorded in the 16-bit mode. After the instrumental delay and phase corrections, the visibilities are combined coherently into a map, the solar SNR is measured on the map, and the SEFD follows from the same solar flux density as in the second method. The noise is estimated from difference images \citep{Macario_2022} rather than from the raw map, in which sidelobes and the Milky Way contribution cannot be neglected. Because this method does not rely on the beamformed data product, it provides an independent check on the second.

\begin{figure*}
\centering
\includegraphics[width=\textwidth]{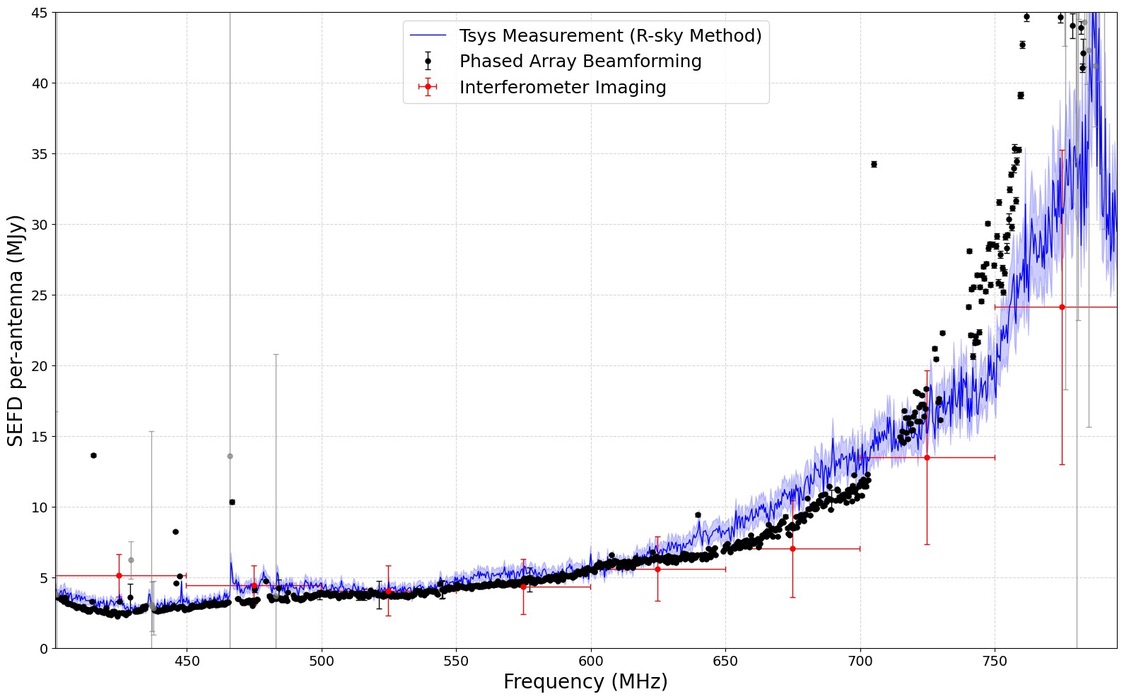}
\caption{Comparison of the SEFD per antenna of OGA16 derived by three independent methods as a function of frequency: the Y-factor measurement of $T_{\rm sys}^{*}$ (shaded band), the beamformed measurement using the Sun (points with error bars), and the interferometric imaging measurement using solar data from all antenna pairs (points with error bars). Both the error bars and the shaded band represent \(1\sigma\) uncertainties.}
\label{fig:SEFD}
\end{figure*}

Figure~\ref{fig:SEFD} compares the per-antenna SEFD from the three methods, where the second, measured on the combined array signal, is multiplied by $N_{\rm ant}=16$. The methods agree within their 1$\sigma$ uncertainties across most of the band, with a typical scatter of $\sim$10\% over 400--600~MHz; we adopt their unweighted mean as the representative per-antenna SEFD in Table~\ref{tab:OGA16_specs} ($\sim$5~MJy over 400--600~MHz, or $\sim$300~kJy for the beamformed array). Above $\sim$650~MHz, all three methods show an increase in SEFD with frequency, consistent with the roll-off of the low-pass filter after the first LNA (Section~\ref{subsec:analogue}), with a larger scatter from lower SNR. Since the Sun and Milky Way contributions are subtracted in the first method, the agreement among the three indicates that the noise estimates of the other two are not significantly biased by the Milky Way, so the SEFD reliably characterizes the sensitivity of OGA16.

\subsection{Radiometer Testing}
\label{subsec:radiometer}

\begin{figure}[h]
\includegraphics[width=\columnwidth]{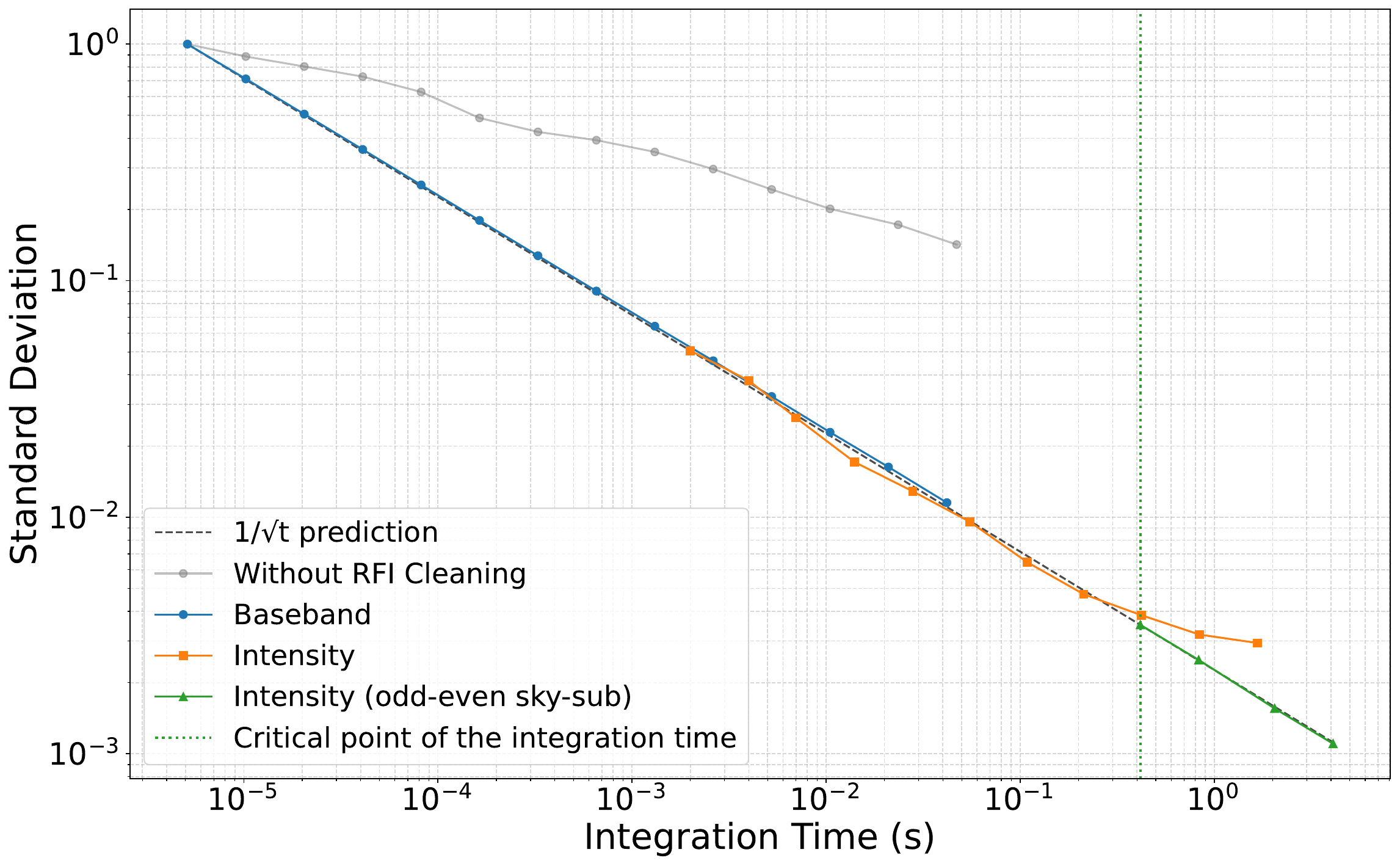}
\caption{
Radiometer test of OGA16. The vertical axis shows the normalized noise standard deviation, and the horizontal axis shows integration time, using baseband data at short integration times and intensity data at longer ones. The reference trend shows the expected $1/\sqrt{t}$ scaling for statistically independent noise. Grey points show the result without RFI cleaning. After RFI removal, the measured noise follows the expected scaling up to $\sim$400~ms, beyond which it departs slightly from the ideal trend. The odd-even sky-subtraction points show the result after subtracting adjacent integrations to remove slowly varying common components, corrected for the expected $\sqrt{2}$ noise penalty from differencing two independent samples.
}
\label{fig:RadiometerTest}
\end{figure}

The SEFD measurements in Section~\ref{subsec:sensitivity} give the absolute sensitivity of OGA16, but do not show whether noise averages down as expected with integration time. We therefore tested whether the root-mean-square (RMS) fluctuation follows the radiometer scaling, $(Bt)^{-1/2}$.

We measured the RMS fluctuation in data segments free of bright astronomical sources as a function of integration time, using baseband and intensity data to cover short and long integration times, respectively (Figure~\ref{fig:RadiometerTest}). Without RFI cleaning, the measured noise deviates from the radiometer prediction across the full range of integration times tested. After RFI removal (the same MAD clipping procedure as in Section~\ref{subsec:sensitivity}), the measured noise follows the radiometer expectation up to an integration time of $\sim$400~ms, indicating that the OGA16 data are dominated by white-noise-like fluctuations over this range. Beyond this critical integration time, the measured RMS departs slightly from the ideal trend. Such departures typically arise from slowly varying components, such as residual RFI, gain drifts, or sky-background variations.

To test whether this excess is caused by such a slowly varying common component, we performed an odd-even sky-subtraction test. Consecutive integrations were divided into odd and even subsets and differenced, removing slowly varying components while retaining the random noise contribution. For independent noise, this differencing introduces a known $\sqrt{2}$ noise penalty.
After correcting for this factor, the sky-subtracted measurements recover the expected radiometer scaling. This indicates that the long-integration deviation is consistent with a removable, low-level correlated component rather than a fundamental sensitivity limit.

% Together with the SEFD estimates in Section~\ref{subsec:sensitivity}, which establish the absolute sensitivity scale, the radiometer test shows that this sensitivity averages down close to the theoretical expectation. These results indicate that OGA16 behaves as a stable, noise-dominated system, supporting its use for observations that require integrating over time to reach sufficient sensitivity, such as calibrator and pulsar observations. 

Together with the SEFD measurements in Section~\ref{subsec:sensitivity}, which establish the absolute sensitivity scale, the radiometer test shows that, after RFI removal, the noise averages down close to the radiometer prediction up to an integration time of $\sim$400~ms. On these timescales, OGA16 is therefore limited by random (white) noise rather than by RFI or gain drifts, supporting its use for observations that require integration, such as calibrator and pulsar observations.

\subsection{Detection of a Giant Radio Pulse from the Crab pulsar}
\label{subsec:CrabGRP}

As a direct verification of the single-station transient capability of OGA16, we examined GRPs from the Crab pulsar captured via the triggered baseband workflow. Crab GRPs are bright, short-duration radio bursts, providing a nearby analogue for FRB-like impulsive signals and a practical test of the workflow described in Section~\ref{subsec:trigger}. 
Following a trigger from the BURSTT main station, the corresponding OGA16 baseband data were written to a hard disk. The beamforming weights were those derived from the solar observation on 2025 November 11 (Section~\ref{subsec:calibration}), 17 days before the observation. We then applied incoherent dedispersion using the known dispersion measure of $\mathrm{DM}=56.7~\mathrm{pc\,cm^{-3}}$ \citep{McKee_2018}.

\begin{figure}[h]
\includegraphics[width=\columnwidth]{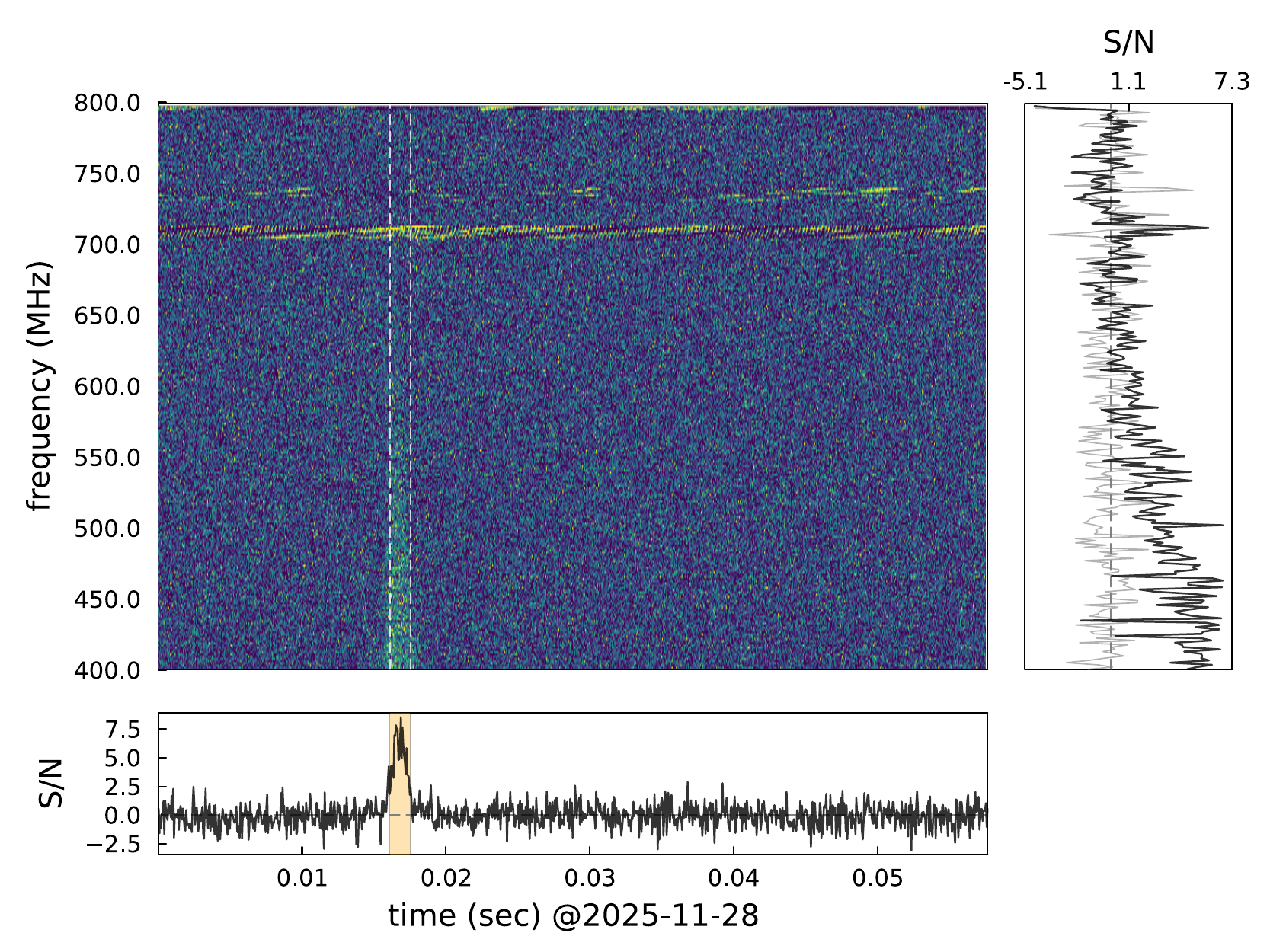}
\caption{Crab GRP detected with OGA16 on 2025 November 28, recorded in the triggered baseband mode and processed as a single-station waterfall after incoherent dedispersion at ${\rm DM}=56.70$~pc~cm$^{-3}$. Main panel: dynamic spectrum (56.3~$\mu$s $\times$ 1.56~MHz) normalized by the off-pulse bandpass; dashed lines mark the 1.41~ms on-pulse window. Bottom: band-averaged (400--800~MHz) profile in units of SNR. Right: spectrum integrated over the on-pulse window (black) and over an off-pulse window of equal width (gray). For the same pulse and on-pulse window, the SNR at OGA16 is $\approx$0.12 times that at the main station over 400--700~MHz.}
\label{fig:CrabGRP}
\end{figure}

Figure~\ref{fig:CrabGRP} shows the first detection of a Crab GRP with OGA16 alone. The band-averaged profile peaks at ${\rm SNR}=8.6$ and the pulse lasts 1.41~ms. Integrating over the on-pulse window gives ${\rm SNR}=27$ over 400--800~MHz and a maximum of ${\rm SNR}=35$ over 400--500~MHz. Using the radiometer equation, $F={\rm SNR}\,{\rm SEFD}\sqrt{W/(n_{\rm pol}\Delta\nu)}$, with ${\rm SEFD}\sim300$~kJy (Section~\ref{subsec:sensitivity}), $n_{\rm pol}=1$, $\Delta\nu=100$~MHz, and $W=1.41$~ms, the fluence over 400--500~MHz is $F\approx3.9\times10^{4}$~Jy~ms (${\sim}28$~kJy averaged over the on-pulse window).

Together with the sensitivity and radiometer results in Sections~\ref{subsec:sensitivity} and \ref{subsec:radiometer}, this detection illustrates the OGA16 transient pipeline operating end to end on a real astrophysical signal, from triggered data capture through dedispersion to detection.

\section{Demonstration of VLBI Fringe Detection}
\label{sec:VLBI}

The final test assessed whether the voltages recorded at OGA16 can be correlated with those of the BURSTT main station. This test builds directly on the real-time trigger performance established in Section~\ref{subsec:trigger}, which showed that OGA16 reliably preserves the relevant baseband data whenever a trigger is received from Taiwan---a prerequisite for any subsequent VLBI correlation. We correlated the triggered baseband data for the Crab GRP described in Section~\ref{subsec:CrabGRP} with simultaneous data from the BURSTT main station in Fushan, 2080~km away, using 1~ms integrations. 

The data were correlated with OCTACOR2, a software-based FX correlator at the Mizusawa VLBI observatory that has supported the VERA project for more than 20 years \citep[e.g.,][]{Honma_2025}. It is built around the GICO3 correlation engine, originally developed by NICT \citep{Kimura_2002} and later adapted for astronomical use, together with SoftCOS, a NAOJ software package handling pre- and post-processing (UVW computation, a priori calibration, correlation mode selection, and FITS conversion). OCTACOR2 supports standard VLBI data formats such as K5-VSI, Mark5B, and VDIF. The BURSTT channelized voltage data were converted into an OCTACOR2-compatible format, correlated using the expected geometric delay model, and searched for a fringe peak in residual delay and fringe-rate space.

\begin{figure*}
\centering
\includegraphics[width=\textwidth]{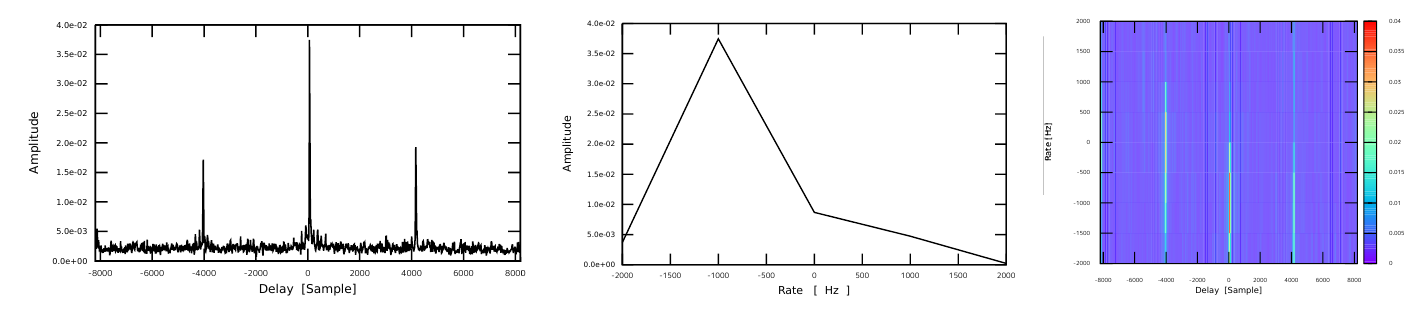}
\caption{VLBI fringe test between OGA16 and the BURSTT main station in Fushan. The left and middle panels show the delay and rate cuts through the fringe peak in the two-dimensional delay--rate map (right), respectively. The horizontal and vertical axes of the right panel represent delay and rate, respectively. A compact fringe peak in both delay and rate shows that the recorded voltages remain coherent between the two stations. The additional peaks near delays of $\approx \pm4096$ samples in the left panel are instrumental artifacts caused by the periodicity of the 4096-point PFB/FFT channelization. The fringe peak has an SNR of 25.5, a residual delay of 453~ns, and a rate in the bin centered at $-1$~kHz (bin width: 1~kHz).}
\label{fig:VLBI_fringe}
\end{figure*}

Figure~\ref{fig:VLBI_fringe} shows the result of the fringe search. An astronomical signal appears as a localized peak once the residual delay and fringe rate---the remaining timing offset and phase variation after applying the geometric model---are correctly compensated, rather than arising from uncorrelated receiver noise or local RFI. We detect the fringe peak at a residual delay of 453~ns, with a peak SNR of 25.5. The residual delay of 453~ns includes the remaining clock offset between the stations, instrumental delays, and the differential ionospheric delay, which are not separated here. The rate resolution is 1~kHz, and the peak lies in the rate bin centered at $-1$~kHz. The origin of this nonzero residual rate has not been identified and will be investigated in future work. The peak is nevertheless compact in both delay and rate, showing that the recorded voltages remain coherent between the two stations. Over the common band of 400--700~MHz, the SNR of the same pulse in a 1~ms window is $\approx$32 at OGA16 and $\approx$260 at the main station, so ideal correlation would give a fringe SNR of $\approx\sqrt{32\times260}\approx90$ (up to a factor of $\approx$1.4, depending on how the SNR is defined). The observed SNR of 25.5 therefore corresponds to a coherence efficiency of roughly 20--30\%. We attribute part of this shortfall to the conversion of the channelized voltages to the correlator format, including 2-bit requantization; optimizing the fringe SNR is left for future work.

This section does not describe a VLBI calibration strategy for FRB observations, which is critical to the science goals of BURSTT and remains a limitation of this work. Such a strategy requires calibrating the inter-station delay, rate, and clock offsets, correcting the ionospheric delay, and determining how long a calibration solution remains valid. The OGA16--main station baseline now provides a testbed for developing this strategy, and the resulting localization precision will be evaluated in future work.

While the sensitivity, radiometer, and Crab GRP tests verify OGA16's single-station performance, the VLBI fringe test verifies the stricter requirement that recorded voltages retain sufficient timing and phase coherence to be combined across stations. The successful fringe detection thus provides a necessary technical step toward a future BURSTT localization network.

\section{Summary and Future Prospects}
\label{sec:summary}

This work demonstrates the end-to-end operation of OGA16, the first international prototype outrigger station of BURSTT, including calibration, single-station detection of a Crab GRP, and VLBI fringe detection with the main station in Fushan. These results provide a practical model for deploying additional BURSTT outriggers at existing radio observatories. The calibration of inter-station delay and phase, and the localization precision, remain to be addressed in future work.

Expanding the BURSTT international VLBI network will move BURSTT toward its goal of localizing approximately 50 FRBs per year with sub-arcsecond accuracy \citep{Lin_2026}. \cite{Lin_2022} estimate that the BURSTT main station alone detects $\sim$100 bright FRBs per year above a fluence of 100~Jy~ms, scaling the FRB rate observed by CHIME/FRB assuming a Euclidean fluence distribution, $N(S)\propto S^{-1.5}$. 
As a reference for stations of similar scale, the VLBI sensitivity between the main station and OGA16, set by their respective SEFDs, the design value of $\sim$5000~Jy for the main station \citep{Lin_2022}, not yet verified, and $\sim$300~kJy for OGA16 (Section~\ref{subsec:sensitivity}),
corresponds to a fluence threshold of $\sim$900~Jy~ms at ${\rm SNR}=10$ over 400--600~MHz. The OGA16--Fushan baseline is therefore expected to contribute $\sim$4 bright FRBs per year toward this goal.

The next step for the Japanese station is to expand the array to 64 antennas (OGA64) and to shift the observing band to the 300--700~MHz band used at Fushan. With a fourfold lower SEFD ($\sim$75~kJy) and a correlated bandwidth of 400~MHz, the VLBI fluence threshold with the main station (design $\mathrm{SEFD}\sim$5000~Jy; \citealt{Lin_2022}) is $\sim$300~Jy~ms at ${\rm SNR}=10$, so that under the same Euclidean scaling the OGA64--Fushan baseline would contribute $\sim$20 bright FRBs per year.

Separately, if future BURSTT science requires longer coherent integration to detect fainter sources, OGA16's hydrogen maser clock (Section~\ref{subsec:clock}) may offer more headroom than the rubidium clocks used at most other stations -- though whether this translates into a real advantage remains to be tested.

%% Please use the acknowledgment and contribution environments.
%% This will be anonomyized when the "anonymous" style option is used.
\begin{acknowledgments}
This work was supported by JST SPRING (JPMJSP2108); the International Graduate Program for Excellence in Earth-Space Science (IGPEES), a World-leading Innovative Graduate Study (WINGS) Program at the University of Tokyo; the International Internship Pilot Program (IIPP) of Taiwan's National Science and Technology Council (NSTC); and the NTHU Tinder Grant (113Q2775E1). BURSTT is supported by Academia Sinica (AS-GCS-114-M02) and the NSTC (113-2923-M-001-003-MY3). 
We also thank Yukitoshi Kanya for contributions to the initial construction of OGA16 at the Ogasawara site.
TH acknowledges support from the NSTC through grants 113-2112-M-005-009-MY3, 114-2123-M-001-002-, and 111-2112-M-005-018-MY3.
\end{acknowledgments}

% \appendix
% \twocolumngrid
% ------------------------------------------------------------------

% ------------------------------------------------------------------


\bibliography{PASP}{}
\bibliographystyle{aasjournalv7}



\end{document}